\documentclass[aps,pra,twocolumn,10pt,superscriptaddress,longbibliography]{revtex4-2}

\usepackage[utf8]{inputenc}
\usepackage[T1]{fontenc}
\usepackage{amsmath,amssymb,amsfonts}
\usepackage{graphicx}
\usepackage[dvipsnames]{xcolor}
\usepackage[caption=false]{subfig}
\usepackage{hyperref}
\hypersetup{colorlinks=true,linkcolor=blue,citecolor=blue,urlcolor=blue}

\newcommand{\ket}[1]{\lvert #1 \rangle}
\newcommand{\bra}[1]{\langle #1 \rvert}

\newcommand{\ketbra}[2]{\lvert #1 \rangle\langle #2 \rvert}
\newcommand{\TS}{\mathrm{TS}}
\newcommand{\HSS}{\mathrm{HSS}}
\newcommand{\Tr}{\operatorname{Tr}}

\begin{document}
	
	\title{Trace-speed metrology: measurement nonseparability and metrological entanglement in noisy two-qubit probes}
	
	\author{Hossein Rangani Jahromi}
	\email{h.ranganijahromi@jahromu.ac.ir; ranganijahromi@gmail.com}
	\affiliation{Physics Department, Faculty of Sciences, Jahrom University, P.B. 74135111, Jahrom, Iran}
	
	\author{Elnaz Alizadeh}
	\affiliation{Physics Department, Faculty of Sciences, Urmia University, P.B. 165, Urmia, Iran}

	\author{Mahdi Amniat-Talab}
	\affiliation{Physics Department, Faculty of Sciences, Urmia University, P.B. 165, Urmia, Iran}
	
	\date{\today}
	
\begin{abstract}
	In noisy phase estimation, accessible phase information is set by surviving coherence and the population of the subspace carrying it. We prove that any finite-dimensional probe---single-system, bipartite, or multipartite---in which only the relative phase of two isolated levels varies, while their populations, coherence magnitude, and complementary subspace remain phase independent, has quantum Fisher information $F_Q = 4\,\mathrm{TS}^2/s$, where $\mathrm{TS}$ is the trace speed (the state's phase-shift rate) and $s$ is that pair's population. We realize this law in two noninteracting qubits prepared in a phase-encoded Bell state mixed with white noise: one undergoes zero-temperature resonant Lorentzian amplitude damping, and the other independent classical pure dephasing. For this family, every single-copy separable measurement with discrete outcomes and every unassisted adaptive protocol of local operations and classical communication on one probe pair with discrete final outcomes yields a classical Fisher information of at most $4\,\mathrm{TS}^2$. A joint Bell-subspace readout attains $F_Q$, equal to $1/s$ times this bound, at the operating phase---strictly larger when $s < 1$ and $\mathrm{TS} > 0$. A statistically significant violation on a calibrated separable probe certifies a nonseparable effective measurement. Under a symmetric local phase generator, a strong-coupling revival drives $F_Q$ above the separable-state limit $1/2$ while every separable or unassisted local readout in these bounded classes stays at or below $1/2$. Trace speed and block-population tracking thus provide a compact, measurable diagnostic for noisy quantum metrology.
\end{abstract}
	\maketitle
	
	\section{Introduction}\label{sec:intro}
	
	Noise affects phase estimation in two ways. Pure dephasing weakens the coherence that carries the phase~\cite{streltsov2017colloquium}, whereas amplitude damping also changes how much population remains in the levels carrying that coherence. In a multipartite device they often act on different qubits at once. This raises a basic question: does the surviving coherence determine the attainable precision, and can separable measurements extract all of it?
	
	How fast a quantum state moves under an infinitesimal phase shift is measured by the trace speed (TS) and the Hilbert--Schmidt speed (HSS), two statistically meaningful, experimentally accessible rates~\cite{gessner2018statistical}. Both have served as probes of open multiqubit systems, from phase estimation to detecting non-Markovian reservoir memory~\cite{jahromi2021hilbert,jahromi2020witnessing,mahdavipour2022memory,alizadeh2025measurable}, where structured environments can temporarily restore lost coherence~\cite{breuer2016colloquium,de2017dynamics,bylicka2014non,chanda2016delineating}. Trace speed has also diagnosed criticality in $PT$- and anti-$PT$-symmetric non-Hermitian models~\cite{alizadeh2026detecting}. Ultimate precision is governed by the quantum Fisher information (QFI)~\cite{braunstein1994statistical}. Whereas those earlier studies established statistical speeds as measurable probes of phase estimation and reservoir memory, the present work asks what these speeds ultimately bound. When the off-diagonal pair carrying the phase is the state's only coherence, both speeds reduce to half the computational-basis $l_1$-norm coherence~\cite{baumgratz2014quantifying}. This coincidence sharpens our first question: is the QFI completely determined by the surviving coherence?
	
	For a single qubit, we find that the answer is yes. We test a pure initial qubit against three classical dephasing spectra: random telegraph noise (RTN), finite-band $1/f^\alpha$ noise, and uniform static disorder~\cite{jahromi2015precision,benedetti2014non,benedetti2014quantum,costa2017enabling,kurt2023interplay,aiache2025non,meng2023dephasing}. In all three cases the state starts pure, evolves to a mixed state, and keeps its QFI exactly equal to four times its squared trace speed. The reason is simple: the two levels sharing the coherence are the only ones present, so they always carry the full population.
	
	That constraint disappears once the same coherence sits inside a larger state space. We therefore study two noninteracting qubits in an isotropic mixture of a phase-encoded Bell state and white noise, the Bell weight ranging from zero to one and spanning separable and entangled probes. Qubit~$A$ couples to a zero-temperature resonant Lorentzian reservoir and undergoes amplitude damping~\cite{Garraway1997,Bellomo2007,rivas2014quantum}, while qubit~$B$ independently experiences one of the three classical dephasing channels above. Such inequivalent local channels are generic in multipartite devices, and prior work has followed entanglement, quantum correlations, and Bell-inequality violations under independent local noise~\cite{adesso2016measures,Benedetti2013,Jiang2011,Hanyecz2025}.
	
	In this hybrid probe the phase lives in the single coherence between the two even-parity states. Initial mixedness already places weight outside this two-state block, and damping reshapes it: decay of the doubly excited state empties the block, while decay of the one-excited state, possible only for a mixed probe, refills it. Whenever the phase acts only through the relative phase of two isolated levels---populations, coherence magnitude, and complement phase independent---surviving coherence and retained population jointly set the QFI, in any finite dimension, whatever the noise mechanism (Sec.~\ref{sec:gen_block_law}).
	
	When coherence survives in a partially emptied block, no measurement treating the qubits separately attains full precision: no single-copy separable measurement with discrete outcomes, and no unassisted adaptive protocol of local operations and classical communication (LOCC) on one probe pair with discrete final outcomes, extracts a classical Fisher information above four times the squared trace speed. Product equatorial measurements attain this limit; a joint Bell-subspace measurement resolves the even- and odd-parity outcomes and reaches the full QFI locally at the operating phase. Coherent readouts can beat adaptive local strategies on noisy probes~\cite{micadei2015coherent}, as shown experimentally on the noisy Werner family~\cite{piera2021experimental}. Our separable bound strengthens this known advantage: in the noiseless limit it already holds for every single-copy discrete-outcome separable readout, not only for the adaptive strategies considered there. Under asymmetric dynamical local noise it extends analytically, still tight and in closed form.
	
	The bound also yields an operational test of measurement nonseparability. If a calibrated separable probe from the family shows a statistically significant excess over the bound, the effective measurement cannot be separable. The test needs no entangled input, no detector tomography: a calibrated probe and controlled statistical uncertainty suffice.
	
	A second, independent certification targets the probe itself. For the symmetric local phase encoding, every separable two-qubit state has a QFI of at most $1/2$~\cite{pezze2009entanglement}. An evolved probe exceeding this limit is necessarily metrologically entangled. Combining the two criteria identifies a sharp regime: the probe is more sensitive than any separable state, yet every single-copy separable or unassisted adaptive LOCC readout with discrete outcomes stays at or below the separable-state limit. We demonstrate it during a strong-coupling revival in Sec.~\ref{sec:two_qubit_dynamics} (Fig.~\ref{fig:two_qubit}).
	
	Together, the two witnesses distinguish two resources: entanglement in the probe and nonseparability in the measurement.
	
Within this single-coherence family, three local Pauli settings---two equatorial, one computational-basis with all four joint outcomes---determine the concurrence and predict both precision limits and the joint-readout gain, without full state tomography. A temporal increase of the trace speed suffices to witness a violation of completely positive (CP) divisibility (Sec.~\ref{sec:models_quantities}). The phase-referenced Bell-target overlap adds what the speeds cannot see, the sign of the product of the channel amplitudes, enabling local correction of deterministic phase inversions.
	
	Section~\ref{sec:models_quantities} defines the metrological quantities and divisibility convention and presents the four noise channels. Section~\ref{sec:single_qubit} establishes the single-qubit benchmark. Section~\ref{sec:two_qubit_metrology} derives the hybrid state and its block-population QFI law, lifts the law to any finite dimension (Sec.~\ref{sec:gen_block_law}; Table~\ref{tab:scope-summary} collects the domain of validity of every result), proves the tight single-copy separable and LOCC bound, and develops both certifications and the witness window. Section~\ref{sec:two_qubit_dynamics} demonstrates the advantage and the window in strong coupling; Sec.~\ref{sec:conclusions} concludes. Proofs and auxiliary formulas are collected in Appendices~\ref{app:single}--\ref{app:channels}.
	
	\section{Models and quantities}\label{sec:models_quantities}
	
	We set $\hbar = 1$ throughout, so Hamiltonian parameters and angular frequencies share units of inverse time. Each qubit lives on $\mathcal{H}_S \cong \mathbb{C}^2$ ($S \in \{A,B\}$) with computational basis $\{\ket{0},\ket{1}\}$, where $\ket{0}\equiv\ket{g}$ is the ground state and $\ket{1}\equiv\ket{e}$ is the excited state. For two qubits, $\mathcal{H}_{AB} = \mathcal{H}_A \otimes \mathcal{H}_B \cong \mathbb{C}^4$ uses the ordered basis $\mathcal{B} = \{\ket{00}, \ket{01}, \ket{10}, \ket{11}\}$, with qubit~$A$ first and qubit~$B$ second. The even- and odd-parity subspaces are $\mathcal{H}_{\mathrm{even}} = \operatorname{span}\{\ket{00},\ket{11}\}$ and $\mathcal{H}_{\mathrm{odd}} = \operatorname{span}\{\ket{01},\ket{10}\}$. All states are density operators ($\rho = \rho^\dagger \ge 0$, $\Tr\rho = 1$) on a finite-dimensional Hilbert space forming a smooth family $\rho(\varphi)$ parameterized by a real phase $\varphi \in \mathbb{R}$.
	
	Two of our diagnostics rely on divisibility, so we fix the convention first. A family of dynamical maps $\{\mathcal{E}(t)\}_{t \ge 0}$ is \emph{CP divisible} if, for every $t_2 \ge t_1 \ge 0$, there exists a completely positive, trace-preserving map $\mathcal{V}(t_2, t_1)$ such that $\mathcal{E}(t_2) = \mathcal{V}(t_2, t_1) \circ \mathcal{E}(t_1)$~\cite{rivas2014quantum}. Divisibility is thus a property of the map family rather than of a single trajectory. Throughout this paper, ``Markovian'' and ``non-Markovian'' refer exclusively to CP divisibility. Trace-distance increases are used below only as sufficient witnesses of its violation for the specific state pairs considered here~\cite{rivas2014quantum,breuer2016colloquium}.
	
	\subsection{Statistical speeds, coherence, fidelity, and Fisher information}\label{sec:quantities}
	
	We begin with the quantities that describe how strongly a state responds to a small phase shift. Throughout this paper, statistical speeds are derivatives with respect to the encoded phase $\varphi$, not evolution time. Starting from the trace distance $D_1(\rho,\sigma) = \tfrac{1}{2}\Tr|\rho-\sigma|$ with $|X| \equiv \sqrt{X^\dagger X}$~\cite{nielsen2012quantum,helstrom1976quantum}, the local rate $\lim_{h\to 0} D_1(\rho(\varphi+h),\rho(\varphi))/|h|$ defines the trace speed~\cite{gessner2018statistical,alizadeh2025measurable},
	\begin{equation}
		\TS[\rho(\varphi)] = \frac{1}{2}\Tr\left|\partial_\varphi\rho(\varphi)\right|.
		\label{eq:TS-def}
	\end{equation}
	Replacing the trace distance by the Hilbert--Schmidt distance $d_{\mathrm{HS}}(\rho,\sigma) = \sqrt{\tfrac{1}{2}\Tr[(\rho-\sigma)^2]}$ yields the Hilbert--Schmidt speed~\cite{jahromi2020witnessing},
	\begin{equation}
		\HSS[\rho(\varphi)] = \sqrt{\frac{1}{2}\Tr\left[(\partial_\varphi\rho(\varphi))^2\right]}.
		\label{eq:HSS-def}
	\end{equation}
	On any finite-dimensional Hilbert space, the sharp rank-dependent relation between trace and Hilbert--Schmidt norms is established in the preprint~\cite{jahromi2026ratio}. In particular, $\HSS \le \TS$, with equality if and only if $\operatorname{rank}(\partial_\varphi\rho) \le 2$ (including $\partial_\varphi\rho = 0$); Appendix~\ref{app:single} gives a brief spectral proof for completeness. Every differentiable qubit family therefore obeys $\TS = \HSS$, whereas in higher dimensions equality requires $\operatorname{rank}(\partial_\varphi\rho) \le 2$.
	
	In a fixed orthonormal basis $\{\ket{i}\}_{i=1}^d$ with matrix elements $\rho_{ij} = \bra{i}\rho\ket{j}$, the $l_1$-norm coherence sums the off-diagonal magnitudes~\cite{baumgratz2014quantifying},
	\begin{equation}
		C_{l_1}(\rho) = \sum_{i \neq j} |\rho_{ij}|.
		\label{eq:Cl1-def}
	\end{equation}
	To compare an evolved state against a reference state $\sigma$, we use the Uhlmann fidelity~\cite{jozsa1994fidelity},
	\begin{equation}
		F(\rho,\sigma) = \left[\Tr\sqrt{\sqrt{\rho}\,\sigma\sqrt{\rho}}\right]^2,
		\label{eq:fidelity-def}
	\end{equation}
	which reduces to the overlap $\bra{\psi}\rho\ket{\psi}$ whenever $\sigma = \ketbra{\psi}{\psi}$ is pure.
	
	While statistical speeds measure local state change, Fisher information sets the attainable precision. For a $\varphi$-independent positive-operator-valued measure (POVM) $\{E_x\}$ ($E_x \ge 0$, $\sum_x E_x = I$) with outcome probabilities $p(x|\varphi) = \Tr[\rho(\varphi)E_x]$, the classical Fisher information (CFI) is
	\begin{equation}
		F_C(\varphi) = \sum_{x:\,p(x|\varphi)>0} \frac{[\partial_\varphi p(x|\varphi)]^2}{p(x|\varphi)}.
		\label{eq:CFI-def}
	\end{equation}
	Equation~\eqref{eq:CFI-def} is the literal pointwise value at regular operating points; singular settings at pure-state boundaries, where an outcome has a quadratic probability zero ($p = \partial_\varphi p = 0$ with $\partial_\varphi^2 p \neq 0$), are evaluated through the local limiting value detailed in Appendices~\ref{app:single} and~\ref{app:hybrid}. Over $M$ independent repetitions ($F_C > 0$), locally unbiased estimators obey the classical Cram\'er--Rao bound $\delta\varphi \ge 1/\sqrt{M F_C(\varphi)}$~\cite{helstrom1976quantum,holevo1982probabilistic}. Maximizing $F_C(\varphi)$ over all POVMs yields the QFI, $F_Q(\varphi) = \max_{\{E_x\}} F_C(\varphi)$, determined by a Hermitian symmetric logarithmic derivative (SLD) $L(\varphi)$ through~\cite{braunstein1994statistical}
	\begin{equation}
		\begin{aligned}
			\partial_\varphi\rho(\varphi) &= \frac{1}{2}\{L(\varphi),\rho(\varphi)\}, \\
			F_Q(\varphi) &= \Tr\bigl[\rho(\varphi) L(\varphi)^2\bigr],
		\end{aligned}
		\label{eq:SLD-QFI-def}
	\end{equation}
	where $\{A,B\} \equiv AB + BA$. Whenever $F_Q(\varphi) > 0$, this gives the quantum Cram\'er--Rao bound (QCRB) $\delta\varphi \ge 1/\sqrt{M F_Q(\varphi)}$. Under standard regularity conditions, projective measurement in an eigenbasis of $L(\varphi)$ attains $F_Q(\varphi)$ locally at the operating phase. This parameter locality is distinct from spatial locality on separate qubits~\cite{braunstein1994statistical}. If the optimal basis depends on the unknown phase, a preliminary coarse estimate and adaptive alignment are required.
	
	\subsection{Classical longitudinal pure dephasing on qubit B}\label{sec:models_B}
	
	Let $\lambda_B > 0$ (units of inverse time) set the classical noise coupling scale on qubit~$B$, defining the dimensionless time $\tau = \lambda_B t$. In the RTN model below, $\xi > 0$ is the switching rate and $\nu > 0$ the coupling amplitude, while $\lambda_B$ is only a unit scale on the $\tau$ axis.
	
	A classical stochastic Hamiltonian proportional to $\sigma_z^{(B)}$ leaves computational-basis populations fixed and averages off-diagonal coherences over random phase histories. In a phase-compensated frame that removes known deterministic precession, all three models below produce a real dephasing factor $D_B$ satisfying $D_B(0) = 1$ and $-1 \le D_B \le 1$. Averaging leaves $\ketbra{0}{0}$ and $\ketbra{1}{1}$ unchanged while multiplying $\ketbra{0}{1}$ and $\ketbra{1}{0}$ by $D_B$ (explicit matrix-unit form in Appendix~\ref{app:single}). The resulting completely positive, trace-preserving (CPTP) channel $\mathcal{E}_B$ mixes $I_B$ and $\sigma_z^{(B)}$ via the Kraus operators
	\begin{equation}
		\begin{aligned}
			E_0^{(B)} &= \sqrt{\frac{1+D_B}{2}}\,I_B, \\
			E_1^{(B)} &= \sqrt{\frac{1-D_B}{2}}\,\sigma_z^{(B)}.
		\end{aligned}
		\label{eq:EB-Kraus}
	\end{equation}
	When $D_B$ becomes negative, the phase-flip operator $\sigma_z^{(B)}$ carries weight above $1/2$.
	
	With the convention of Sec.~\ref{sec:models_quantities}, this real pure-dephasing family has a one-function criterion: the map is CP divisible if and only if $|D_B(t)|$ is nonincreasing for all $t \ge 0$. The intermediate coherence multiplier must obey $|D_B(t_2)/D_B(t_1)| \le 1$, and once $D_B$ hits zero it cannot revive. We consider three realizations of $D_B$.
	
	\paragraph*{Model 1: Random telegraph noise (RTN).} A single bistable fluctuator $c(t) \in \{-1,+1\}$ switches symmetrically at rate $\xi > 0$ with $P[c(0)=\pm 1] = 1/2$, coupling via $H_B(t) = \varepsilon_0 \sigma_z^{(B)} + \nu c(t)\sigma_z^{(B)}$, where $2\varepsilon_0$ is the deterministic splitting~\cite{jahromi2015precision,benedetti2014non}. Removing the deterministic precession $e^{-i\varepsilon_0 t \sigma_z^{(B)}}$ and averaging over telegraph paths gives $D_B(t) = K(t)$~\cite{jahromi2015precision,benedetti2014non},
	\begin{equation}
		\begin{split}
			K(t) &= e^{-\xi t}\Bigl[\cosh(\chi_{\mathrm{RTN}} t) \\
			&\quad + \frac{\xi}{\chi_{\mathrm{RTN}}}\sinh(\chi_{\mathrm{RTN}} t)\Bigr],
		\end{split}
		\label{eq:K-RTN}
	\end{equation}
	with $\chi_{\mathrm{RTN}} = \sqrt{\xi^2 - 4\nu^2}$. With $\gamma_{\mathrm{RTN}} \equiv \xi/\nu$, the evolution is CP divisible for $\gamma_{\mathrm{RTN}} \ge 2$: $K(t) > 0$ decays monotonically and reduces to $K(t) = e^{-\xi t}(1+\xi t)$ at the threshold. For $\gamma_{\mathrm{RTN}} < 2$, writing $\chi_{\mathrm{RTN}} = i\omega_{\mathrm{RTN}}$ with $\omega_{\mathrm{RTN}} = \sqrt{4\nu^2-\xi^2} > 0$ yields the real oscillatory kernel
	\begin{equation}
		\begin{split}
			K(t) &= e^{-\xi t}\Bigl[\cos(\omega_{\mathrm{RTN}} t) \\
			&\quad + \frac{\xi}{\omega_{\mathrm{RTN}}}\sin(\omega_{\mathrm{RTN}} t)\Bigr].
		\end{split}
		\label{eq:K-RTN-osc}
	\end{equation}
	Here $K(t)$ changes sign and $|K(t)|$ revives, so the map is non-CP-divisible.
	
	\paragraph*{Model 2: Finite-band $1/f^\alpha$ colored noise.} Qubit~$B$ couples with equal strength $\lambda_B > 0$ to $N_f \in \mathbb{Z}_{>0}$ independent symmetric telegraph fluctuators. The coupling Hamiltonian is $H_B(t) = \epsilon_{\mathrm{off}} I_2 + \lambda_B \sum_{j=1}^{N_f} c_j(t)\sigma_z^{(B)}$, where the offset term $\epsilon_{\mathrm{off}} I_2$ contributes only a global phase~\cite{benedetti2014non,benedetti2014quantum}. Setting $\nu = \lambda_B$ and $\gamma \equiv \xi/\lambda_B > 0$ in Eq.~\eqref{eq:K-RTN} gives the single-fluctuator kernel $\kappa(\tau,\gamma)$~\cite{benedetti2014non,benedetti2014quantum} (explicit piecewise form in Appendix~\ref{app:channels}). Each fluctuator's rate is drawn independently on $[\gamma_1,\gamma_2]$ ($0<\gamma_1<\gamma_2$) from the normalized density~\cite{benedetti2014quantum}
	\begin{equation}
		P_\alpha(\gamma) =
		\begin{cases}
			\dfrac{1}{\gamma\ln(\gamma_2/\gamma_1)}, & \alpha = 1 \ \text{(pink)}, \\[8pt]
			\dfrac{\gamma_1\gamma_2}{\gamma^2(\gamma_2-\gamma_1)}, & \alpha = 2 \ \text{(brown)}.
		\end{cases}
		\label{eq:P-alpha}
	\end{equation}
	Averaging the single-fluctuator Lorentzian spectrum over $P_\alpha(\gamma)$ yields an approximate $1/f^\alpha$ spectrum~\cite{benedetti2014quantum}, with the intermediate band set by $\gamma_1$ and $\gamma_2$. Because the fluctuator trajectories and rate draws are mutually independent with equal couplings, the ensemble-averaged factor $D_B(\tau) = \Omega(\tau)$ factorizes as
	\begin{equation}
		\begin{aligned}
			\Omega(\tau) &= \bigl[g_\alpha(\tau)\bigr]^{N_f}, \\
			g_\alpha(\tau) &= \int_{\gamma_1}^{\gamma_2} P_\alpha(\gamma)\,\kappa(\tau,\gamma)\,d\gamma,
		\end{aligned}
		\label{eq:Omega-col}
	\end{equation}
	where $|g_\alpha(\tau)| \le 1$. By our pure-dephasing criterion, the averaged colored-noise channel is CP divisible if and only if $|g_\alpha(\tau)|$ is nonincreasing. Whenever $\gamma_1 \ge 2$, every integrand $\kappa(\tau,\gamma)$ is positive and nonincreasing, guaranteeing CP divisibility. For $\gamma_1 < 2$, sub-threshold rates alone do not settle divisibility and $|g_\alpha(\tau)|$ must be checked directly; any sign reversal followed by a revival signals non-CP-divisible dynamics. (For a single fixed device with heterogeneous rates $\{\gamma_j\}$, the ensemble power $[g_\alpha(\tau)]^{N_f}$ would be replaced by $\prod_{j=1}^{N_f}\kappa(\tau,\gamma_j)$.)
	
	\paragraph*{Model 3: Uniform static disorder.} During each run a constant field $H_B = \lambda_B c \sigma_z^{(B)}$ acts on qubit~$B$, with $c$ drawn uniformly from $[-\Delta/2,\Delta/2]$ ($\Delta > 0$). Averaging $e^{-2ic\tau}$ gives $D_B(\tau) = \Gamma(\tau)$,
	\begin{equation}
		\Gamma(\tau) = \frac{1}{\Delta}\int_{-\Delta/2}^{\Delta/2} e^{-2ic\tau}\,dc
		= \frac{\sin(\Delta\tau)}{\Delta\tau}, \quad \Gamma(0) = 1.
		\label{eq:Gamma-static}
	\end{equation}
	Although each realization is static, the ensemble-averaged factor $|\Gamma(\tau)|$ shows successive revival lobes with an algebraically decaying envelope, so the channel is not CP divisible on the full interval $\tau \ge 0$.
	
	\subsection{Resonant Lorentzian amplitude damping on qubit A}\label{sec:models_A}
	
	In the hybrid model of Secs.~\ref{sec:two_qubit_metrology} and \ref{sec:two_qubit_dynamics}, qubit~$A$ couples to an independent zero-temperature bosonic reservoir in its vacuum state. Unlike pure dephasing, amplitude damping relaxes excited-state population to the ground state and is non-unital. We use the resonant damped Jaynes--Cummings model in the rotating-wave approximation (RWA)~\cite{Garraway1997,Bellomo2007,breuer2007theory,rivas2014quantum} with a Lorentzian spectral density. The corresponding reservoir correlation function is exponential,
	\begin{equation}
		\begin{aligned}
			J(\omega) &= \frac{1}{2\pi}\frac{\gamma_{0A}\lambda_A^2}{(\omega_0-\omega)^2 + \lambda_A^2}, \\
			f(t-t') &= \frac{\gamma_{0A}\lambda_A}{2} e^{-\lambda_A|t-t'|},
		\end{aligned}
		\label{eq:J-Lorentz}
	\end{equation}
	where $\omega_0$ is the qubit transition frequency, $\lambda_A > 0$ is the spectral width, and $\gamma_{0A} > 0$ is the coupling rate. The exponential correlation function uses the standard extended-Lorentzian approximation, which extends the frequency integral over the entire real line. For a physical positive-frequency bosonic reservoir, this holds in the near-resonance, narrow-band regime ($\omega_0 \gg \lambda_A$). Throughout, strong coupling ($2\gamma_{0A} > \lambda_A$) is strong relative to the reservoir spectral width $\lambda_A$, not ultrastrong relative to the qubit transition frequency $\omega_0$. The RWA and the extended-Lorentzian model remain controlled in the hierarchy $\omega_0 \gg \lambda_A, \gamma_{0A}$, which keeps the effective vacuum-Rabi coupling scale $\sqrt{\gamma_{0A}\lambda_A/2}$ well below $\omega_0$.
	
Solving the excited-state amplitude equation (Appendix~\ref{app:channels}) gives the survival amplitude~\cite{Bellomo2007}
\begin{equation}
	\begin{split}
		G_A(t) &= e^{-\lambda_A t/2}\Bigl[\cosh\!\left(\frac{\chi_A t}{2}\right) \\
		&\quad + \frac{\lambda_A}{\chi_A}\sinh\!\left(\frac{\chi_A t}{2}\right)\Bigr],
	\end{split}
	\label{eq:GA-phys}
\end{equation}
with $\chi_A = \sqrt{\lambda_A^2 - 2\gamma_{0A}\lambda_A}$. In weak coupling ($2\gamma_{0A} \le \lambda_A$), $G_A(t) > 0$ decays monotonically and reduces to $e^{-\lambda_A t/2}(1+\lambda_A t/2)$ at $2\gamma_{0A} = \lambda_A$. In strong coupling ($2\gamma_{0A} > \lambda_A$), setting $\chi_A = i\omega_A$ with $\omega_A = \sqrt{2\gamma_{0A}\lambda_A - \lambda_A^2} > 0$ yields the real oscillatory amplitude
\begin{equation}
	\begin{split}
		G_A(t) &= e^{-\lambda_A t/2}\Bigl[\cos\!\left(\frac{\omega_A t}{2}\right) \\
		&\quad + \frac{\lambda_A}{\omega_A}\sin\!\left(\frac{\omega_A t}{2}\right)\Bigr],
	\end{split}
	\label{eq:GA-osc}
\end{equation}
which repeatedly changes sign and revives $|G_A(t)|$. On the dimensionless axis $\tau = \lambda_B t$, the ratios $a_A = \lambda_A/\lambda_B$ and $b_A = \gamma_{0A}/\lambda_B$ replace $(\lambda_A t, \chi_A t, \omega_A t)$ by $(a_A\tau, q_A\tau, \widetilde{q}_A\tau)$, where $q_A = \sqrt{a_A^2 - 2a_A b_A}$ and $\widetilde{q}_A = \sqrt{2a_A b_A - a_A^2}$. The strong-coupling parameters used in Fig.~\ref{fig:two_qubit} ($a_A = 0.2$, $b_A = 5.0$) give $\gamma_{0A}/\lambda_A = b_A/a_A = 25$: strong coupling relative to the reservoir width, entirely compatible with the hierarchy $\omega_0 \gg \lambda_A, \gamma_{0A}$.

With survival probability $\eta_A(t) \equiv |G_A(t)|^2 \in [0,1]$ (Appendix~\ref{app:channels}), the amplitude-damping map $\mathcal{E}_A$ is generated by the Kraus operators
\begin{equation}
	W_0^{(A)} = \ketbra{0}{0} + G_A\ketbra{1}{1}, \quad
	W_1^{(A)} = \sqrt{1 - \eta_A}\,\ketbra{0}{1}.
	\label{eq:KA-Kraus}
\end{equation}
This map leaves $\ketbra{0}{0}$ invariant, sends $\ketbra{1}{1}$ to $(1-\eta_A)\ketbra{0}{0} + \eta_A\ketbra{1}{1}$, and multiplies $\ketbra{1}{0}$ ($\ketbra{0}{1}$) by $G_A$ ($G_A^*$), as collected in Appendix~\ref{app:hybrid}. Although $G_A$ is real on resonance, retaining $G_A^*$ keeps Hermiticity manifest. Whenever $G_A(t_1) \neq 0$, the intermediate map $\mathcal{V}(t_2, t_1) = \mathcal{E}_A(t_2) \circ \mathcal{E}_A(t_1)^{-1}$ has the same amplitude-damping form with survival amplitude $g(t_2, t_1) = G_A(t_2)/G_A(t_1)$, and is completely positive precisely when $|g(t_2, t_1)| \le 1$. If instead $G_A(t_1) = 0$, then $\eta_A(t_1) = 0$ and $\mathcal{E}_A(t_1)$ resets every state to $\ketbra{0}{0}$, so CP divisibility forces $G_A(t_2) = 0$ for all $t_2 \ge t_1$. By the CP-divisibility definition of Sec.~\ref{sec:models_quantities}, $\mathcal{E}_A$ is therefore CP divisible if and only if $|G_A(t)|$ is nonincreasing for all $t \ge 0$, that is, while its instantaneous decay rate stays nonnegative away from the zeros of $G_A(t)$. Consequently, the weak-coupling regime ($2\gamma_{0A} \le \lambda_A$) is CP divisible, whereas the strong-coupling regime ($2\gamma_{0A} > \lambda_A$) is non-CP-divisible.
	
	\section{Single-qubit pure-dephasing benchmark}\label{sec:single_qubit}
	
	We now establish the benchmark identities for a pure initial single-qubit probe under real pure dephasing~\eqref{eq:EB-Kraus}. Because the populations remain fixed on a two-level space of unit trace, this setting shows cleanly how surviving coherence controls phase-estimation precision.
	
	\subsection{Speed--coherence locking and signed fidelity}\label{sec:single_exact}
	
	Prepare the qubit in a pure state with polar angle $\theta \in [0,\pi]$ ($\sin\theta \ge 0$) and encoded phase $\varphi \in \mathbb{R}$,
	\begin{equation}
		\ket{\psi_0} = \cos\frac{\theta}{2}\ket{0} + e^{i\varphi}\sin\frac{\theta}{2}\ket{1}.
		\label{eq:psi0-1q}
	\end{equation}
	Under the pure-dephasing channel~\eqref{eq:EB-Kraus} with real factor $D_B \in [-1,1]$, the state evolves to
	\begin{equation}
		\rho_{D_B} =
		\begin{pmatrix}
			\cos^2(\theta/2) & \tfrac{1}{2}\sin\theta\,e^{-i\varphi}D_B \\[2pt]
			\tfrac{1}{2}\sin\theta\,e^{i\varphi}D_B & \sin^2(\theta/2)
		\end{pmatrix},
		\label{eq:rho-1q}
	\end{equation}
	which is mixed whenever $|D_B| < 1$ and $\sin\theta > 0$. Since the diagonal populations are independent of $\varphi$, phase shifts act only on the single off-diagonal coherence, and $\partial_\varphi\rho_{D_B}$ has eigenvalues $\pm\tfrac{1}{2}\sin\theta\,|D_B|$ (Appendix~\ref{app:single}). Equations~\eqref{eq:TS-def}--\eqref{eq:Cl1-def} then give
	\begin{equation}
		\TS = \HSS = \frac{1}{2}C_{l_1} = \frac{1}{2}\sin\theta\,|D_B|.
		\label{eq:speed-coh-1q}
	\end{equation}
	Here $\TS = \HSS$ holds for any differentiable qubit family, while $\TS = \tfrac{1}{2}C_{l_1}$ reflects the single-coherence computational-basis form~\eqref{eq:rho-1q}.
	
	Whereas $\TS$ and $C_{l_1}$ depend only on $|D_B|$, the initial-state fidelity $F = \bra{\psi_0}\rho_{D_B}\ket{\psi_0}$ also tracks the sign of $D_B$:
	\begin{equation}
		\begin{aligned}
			F &= 1 - \frac{1}{2}\sin^2\theta\,(1 - D_B) \\
			&= F_{\mathrm{deph}} + \frac{1}{2}\sin^2\theta\,D_B, \\
			F_{\mathrm{deph}} &\equiv 1 - \frac{1}{2}\sin^2\theta,
		\end{aligned}
		\label{eq:F-1q}
	\end{equation}
	where $F_{\mathrm{deph}}$ is the fully dephased baseline ($D_B = 0$). Writing $D_B = \operatorname{sgn}(D_B)|D_B|$ ($\operatorname{sgn}(0)=0$) links this signed deviation directly to the statistical speed:
	\begin{equation}
		\begin{split}
			F - F_{\mathrm{deph}} &= \sin\theta\,\operatorname{sgn}(D_B)\,\TS \\
			&= \frac{1}{2}\sin\theta\,\operatorname{sgn}(D_B)\,C_{l_1}.
		\end{split}
		\label{eq:F-TS-1q}
	\end{equation}
	Evaluating $F$ requires knowing $\varphi$ relative to a calibrated phase reference; without one, the joint shift $(\varphi, D_B) \mapsto (\varphi+\pi, -D_B)$ leaves $\rho_{D_B}$ unchanged, hiding $\operatorname{sgn}(D_B)$. With a reference available, away from zeros of $D_B$, revival peaks of $\TS$ align with fidelity maxima when $D_B > 0$ and with fidelity minima when $D_B < 0$.
	
	\subsection{Phase-sign correction, QFI, optimal measurement, and CP-divisibility witness}\label{sec:single_ops}
	
	Applying $\sigma_z$ after the pure-dephasing channel~\eqref{eq:EB-Kraus}, $\rho \mapsto \sigma_z\mathcal{E}_B(\rho)\sigma_z$, flips the sign of $D_B$. When $\operatorname{sgn}(D_B)$ is known relative to the phase reference, the better operation from $\{I,\sigma_z\}$ replaces $D_B$ by $|D_B|$ in Eq.~\eqref{eq:F-1q} and raises the fidelity to $F_{\mathrm{corr}} = F_{\mathrm{deph}} + \sin\theta\,\TS$. This local unitary removes the deterministic $\pi$ phase inversion on negative lobes ($D_B < 0$) without restoring lost coherence magnitude ($|D_B| < 1$).
	
	Solving the SLD equation~\eqref{eq:SLD-QFI-def} for $\rho_{D_B}$ over the full closed domain $\theta \in [0,\pi]$ and $D_B \in [-1,1]$, including the pure boundary $|D_B| = 1$ (Appendix~\ref{app:single}), yields $F_Q(\varphi) = \sin^2\theta\,D_B^2$. Hence,
	\begin{equation}
		F_Q(\varphi) = 4\TS^2 = 4\HSS^2 = C_{l_1}^2,
		\label{eq:FQ-TS-1q}
	\end{equation}
	giving a finite QCRB $\delta\varphi \ge 1/(2\sqrt{M}\,\TS)$ whenever $\TS > 0$. Projective measurement in the equatorial basis $\Pi_\pm(\vartheta) = \tfrac{1}{2}(I_2 \pm \cos\vartheta\,\sigma_x \pm \sin\vartheta\,\sigma_y)$ attains $F_Q$ locally at the operating phase for $\vartheta = \varphi \pm \pi/2$ (full CFI expression and boundary cases in Appendix~\ref{app:single}). Because the optimal angle depends on $\varphi$, saturating the QCRB for an unknown phase requires preliminary estimation and adaptive alignment.
	
	Finally, comparing two states~\eqref{eq:rho-1q} sharing $\theta$ with phases separated by $\zeta \in (0,2\pi)$ yields the phase-shifted trace-distance identity (Appendix~\ref{app:single})
	\begin{equation}
		\begin{aligned}
			D_1\bigl(\rho_{D_B}(\varphi+\zeta), \rho_{D_B}(\varphi)\bigr) &= 2\TS\,|\sin(\zeta/2)|, \\
			\frac{d}{dt}D_1 &= 2|\sin(\zeta/2)|\,\partial_t\TS,
		\end{aligned}
		\label{eq:D1-1q}
	\end{equation}
	valid away from simple sign-changing zeros of $D_B(t)$. Since CP-divisible dynamics cannot increase trace distance, any interval with $\partial_t\TS > 0$ provides a sufficient---though not necessary---witness of CP-divisibility breaking for this input pair.
	
	\subsection{Behavior across the three classical noise models}\label{sec:single_apps}
	
\begin{figure*}[t]
		\centering
		\subfloat[Non-Markovian ($\gamma_{\mathrm{RTN}}<2$), $\xi=140$, $\nu=500$.\label{fig:rtn_non}]{\includegraphics[width=0.47\textwidth]{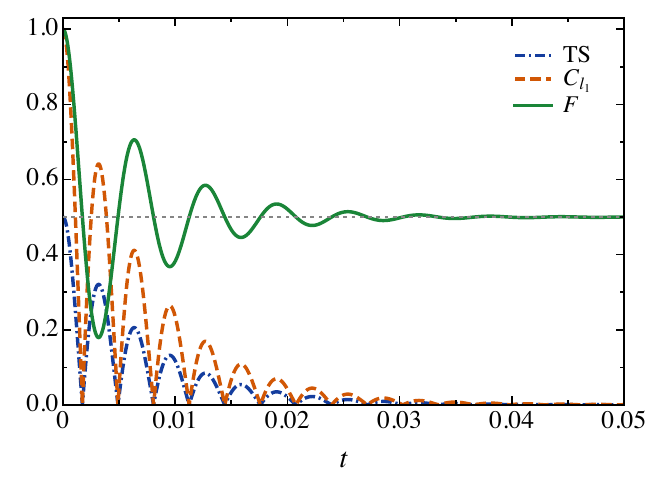}}
		\hfill
		\subfloat[Markovian ($\gamma_{\mathrm{RTN}}>2$), $\xi=500$, $\nu=200$.\label{fig:rtn_markov}]{\includegraphics[width=0.47\textwidth]{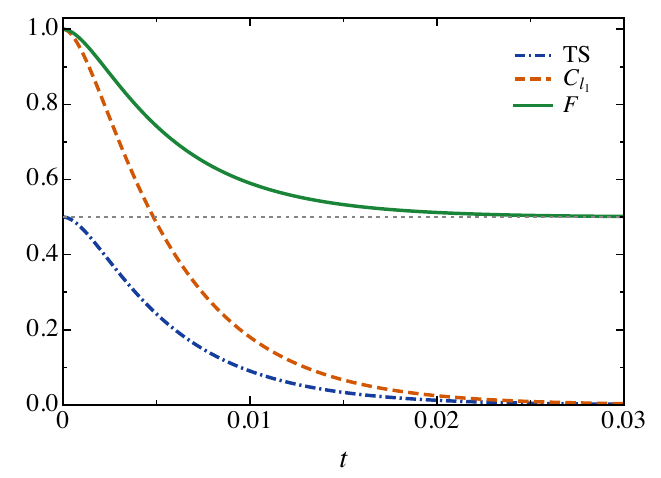}}
	\caption{Single-qubit RTN dephasing for an equatorial initial probe ($\theta=\pi/2$) in the phase-compensated frame ($\varepsilon_0=0$) versus time $t$ (arbitrary time units, with $\xi$ and $\nu$ in inverse units), showing unscaled $\TS=|K|/2$, $C_{l_1}=|K|=2\TS$, and $F=(1+K)/2$ with dephased baseline $F_{\mathrm{deph}}=1/2$. Panel~(a) illustrates the non-CP-divisible regime ($\gamma_{\mathrm{RTN}}<2$), where $K(t)$ oscillates and changes sign; panel~(b) shows the CP-divisible regime ($\gamma_{\mathrm{RTN}}>2$), where $K(t)$ decays monotonically. By Eq.~\eqref{eq:FQ-TS-1q}, $F_Q=4\TS^2$ (not plotted) shares the exact zeros and extrema times of $\TS$.}
		\label{fig:rtn}
	\end{figure*}

\begin{figure*}[t]
		\centering
		\subfloat[Pink noise ($\alpha=1$), $N_f=3$ (odd).\label{fig:parity_pink_odd}]{\includegraphics[width=0.47\textwidth]{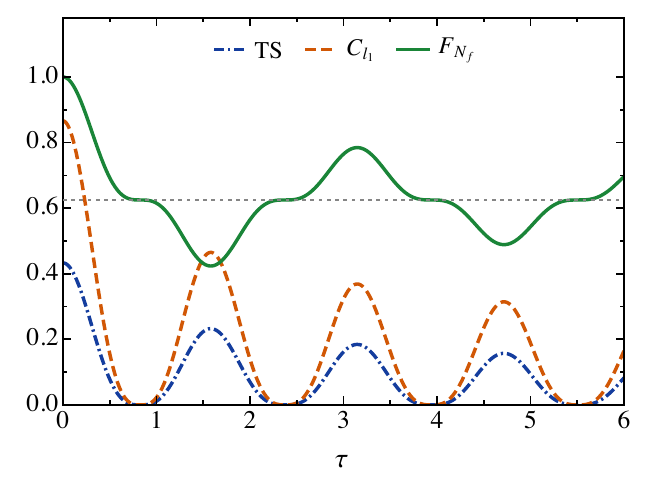}}
		\hfill
		\subfloat[Pink noise ($\alpha=1$), $N_f=4$ (even).\label{fig:parity_pink_even}]{\includegraphics[width=0.47\textwidth]{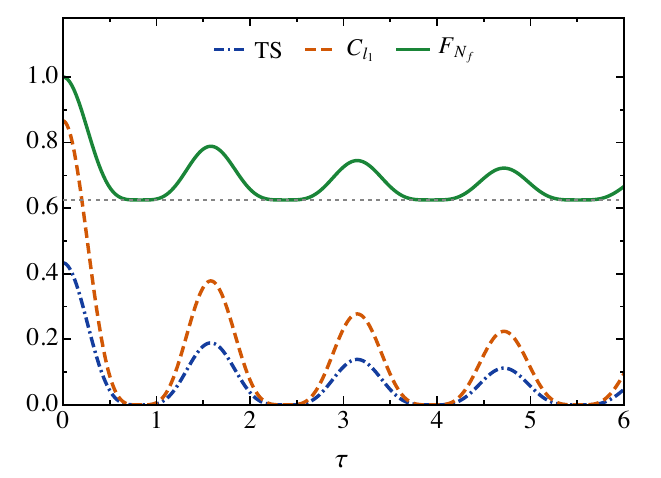}}
		
		\vspace{3mm}
		
		\subfloat[Brown noise ($\alpha=2$), $N_f=3$ (odd).\label{fig:parity_brown_odd}]{\includegraphics[width=0.47\textwidth]{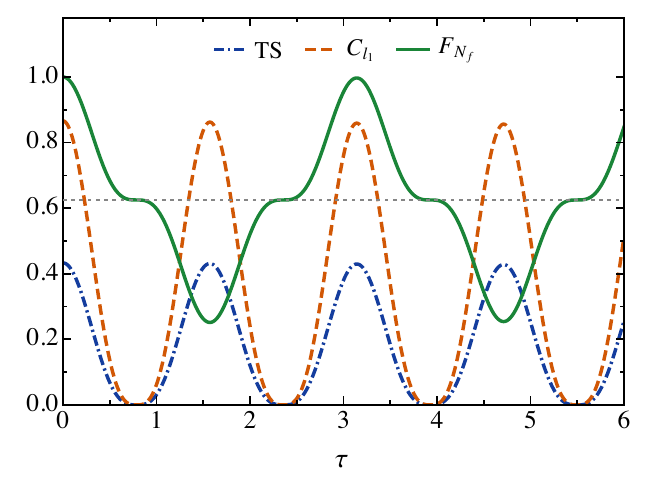}}
		\hfill
		\subfloat[Brown noise ($\alpha=2$), $N_f=4$ (even).\label{fig:parity_brown_even}]{\includegraphics[width=0.47\textwidth]{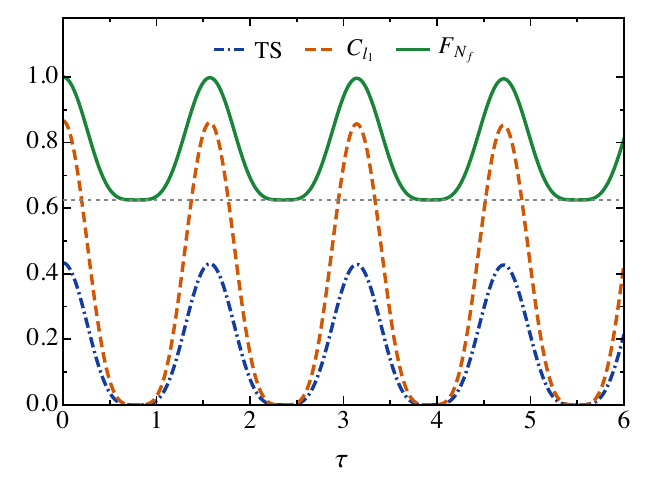}}
		\caption{Single-qubit response to finite-band colored noise versus dimensionless time $\tau=\lambda_B t$ for $[\gamma_1,\gamma_2]=[10^{-4},2]$ and $\theta=\pi/3$, showing unscaled $\TS$, $C_{l_1}=2\TS$, and $F_{N_f}$ with dephased baseline $F_{\mathrm{deph}}=5/8=0.625$. For odd $N_f=3$ [panels~(a),(c)], $F_{N_f}$ alternates above and below $F_{\mathrm{deph}}$ with $\operatorname{sgn}(g_\alpha)$; for even $N_f=4$ [panels~(b),(d)], $F_{N_f} \ge F_{\mathrm{deph}}$ at all times. Unplotted $F_Q=4\TS^2$ vanishes with $\TS$ at every zero of $g_\alpha$.}
		\label{fig:parity}
	\end{figure*}

\begin{figure}[t]
		\centering
		\includegraphics[width=\columnwidth]{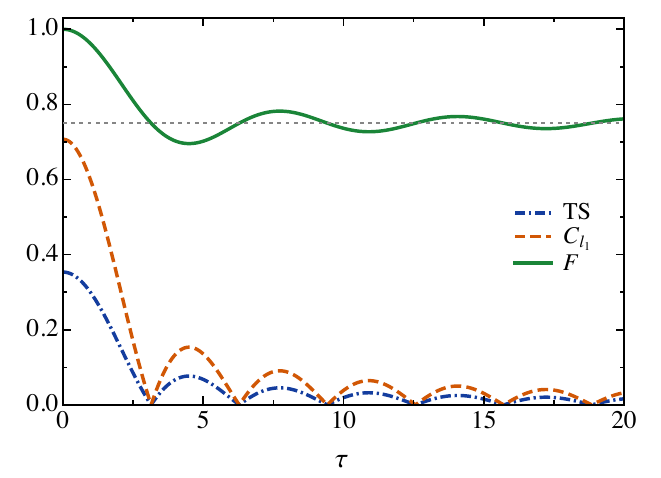}
		\caption{Single-qubit benchmark under uniform static disorder versus $\tau=\lambda_B t$ for $\theta=\pi/4$ and $\Delta=1$, showing unscaled $\TS$, $C_{l_1}=2\TS$, and $F$ with dephased baseline $F_{\mathrm{deph}}=3/4$. At every zero $\tau_n=n\pi/\Delta$, $\TS$ vanishes together with unplotted $F_Q=4\TS^2$ while $F$ returns to $3/4$.}
		\label{fig:static}
	\end{figure}

	Substituting $D_B = K$, $\Omega$, or $\Gamma$ into Eqs.~\eqref{eq:speed-coh-1q}, \eqref{eq:F-1q}, and \eqref{eq:FQ-TS-1q} shows a common structure across all three dephasing spectra. Because $\TS = \tfrac{1}{2}C_{l_1}$ and $F_Q = 4\TS^2$ depend only on $|D_B|$, they vanish together at every zero of $D_B$ and share the same revival-extrema times. The fidelity $F$ instead returns to $F_{\mathrm{deph}}$ at each zero and oscillates above or below it according to $\operatorname{sgn}(D_B)$. Since $F_Q = 4\TS^2$ follows directly from $\TS$, Figs.~\ref{fig:rtn}--\ref{fig:static} display the unscaled curves $\TS$, $C_{l_1}$, and $F$ to highlight the distinct temporal features of each noise model.
	
	\paragraph*{Random telegraph noise.} For an equatorial probe ($\theta = \pi/2$) in the phase-compensated frame ($\varepsilon_0 = 0$), Fig.~\ref{fig:rtn} contrasts the two RTN regimes. In the non-CP-divisible regime ($\gamma_{\mathrm{RTN}} < 2$) of Fig.~\ref{fig:rtn}(a), $K(t)$ oscillates under an exponential envelope and changes sign across its zeros (Appendix~\ref{app:channels}). Fidelity therefore alternates between minima on negative lobes ($K < 0$, indicating a net $\pi$ phase inversion) and maxima on positive lobes ($K > 0$), crossing $1/2$ at every zero. In the CP-divisible regime ($\gamma_{\mathrm{RTN}} \ge 2$) of Fig.~\ref{fig:rtn}(b), $K(t) > 0$ decays monotonically without revivals, and $F$ approaches $1/2$ from above.
	
	\paragraph*{Finite-band $1/f^\alpha$ colored noise.} Denote by $F_{N_f}(\tau)$ the single-qubit initial-state fidelity for an $N_f$-fluctuator ensemble. Under Eq.~\eqref{eq:Omega-col}, $D_B(\tau) = [g_\alpha(\tau)]^{N_f}$ imposes a simple parity rule on signed fidelity while leaving the zeros and extrema times of $\TS$ and $F_Q$ unchanged (Fig.~\ref{fig:parity}). For odd $N_f$, $F_{N_f}(\tau)$ swings above and below $F_{\mathrm{deph}}$ with $\operatorname{sgn}(g_\alpha)$ [Figs.~\ref{fig:parity}(a) and \ref{fig:parity}(c)]. For even $N_f$, $[g_\alpha(\tau)]^{N_f} \ge 0$ keeps $F_{N_f}(\tau) \ge F_{\mathrm{deph}}$ at all times, so every revival peak of $\TS$ aligns with a fidelity maximum [Figs.~\ref{fig:parity}(b) and \ref{fig:parity}(d)]. Whenever $0 < |g_\alpha(\tau)| < 1$ and $\sin\theta > 0$, the QCRB grows exponentially with fluctuator number as $|g_\alpha(\tau)|^{-N_f}$. On the rate band $[\gamma_1,\gamma_2] = [10^{-4},2]$ of Fig.~\ref{fig:parity}, $g_\alpha(\tau)$ changes sign and revives, confirming non-CP-divisible dynamics; pink and brown densities yield distinct temporal profiles under the same parity law.
	
	\paragraph*{Uniform static disorder.} For $D_B(\tau) = \Gamma(\tau) = \sin(\Delta\tau)/(\Delta\tau)$, the dephasing factor vanishes periodically at $\tau_n = n\pi/\Delta$ ($n = 1,2,\ldots$) and flips sign across every zero (Fig.~\ref{fig:static}). Unlike the exponentially damped revivals of RTN, static disorder exhibits an algebraically decaying $1/(\Delta\tau)$ revival envelope, with $F$ oscillating symmetrically above and below $F_{\mathrm{deph}}$ on successive lobes.
	
	We now turn to the hybrid two-qubit probe, where initial mixedness and amplitude damping reduce the population retained inside the even-parity block.
	
	\section{Hybrid two-qubit metrology and overlap}\label{sec:two_qubit_metrology}
	
	We now consider two noninteracting qubits on $\mathcal{H}_{AB} = \mathcal{H}_A \otimes \mathcal{H}_B$ in the ordered computational basis $\mathcal{B} = \{\ket{00}, \ket{01}, \ket{10}, \ket{11}\}$. Qubit~$A$ undergoes zero-temperature resonant Lorentzian amplitude damping $\mathcal{E}_A$ [Eq.~\eqref{eq:KA-Kraus}], while qubit~$B$ independently experiences one of the three classical pure-dephasing channels $\mathcal{E}_B$ [Eq.~\eqref{eq:EB-Kraus}] with real factor $D_B \in \{K(\tau/\lambda_B), \Omega(\tau), \Gamma(\tau)\}$. Throughout, we work in a phase-compensated frame.
	
	\subsection{Initial probe and evolved hybrid state}\label{sec:two_qubit_state}
	
	Starting from the phase-encoded Bell state $\ket{\Phi_\varphi^+} = (\ket{00} + e^{i\varphi}\ket{11})/\sqrt{2}$ ($\varphi \in \mathbb{R}$), we mix it with white noise to form the isotropic Bell-diagonal probe
	\begin{equation}
		\begin{aligned}
			\rho_0(\varphi) &= \mu \ketbra{\Phi_\varphi^+}{\Phi_\varphi^+} + \frac{1-\mu}{4}I_4 \\
			&= \frac{1}{4}
			\begin{pmatrix}
				1+\mu & 0 & 0 & 2\mu e^{-i\varphi} \\
				0 & 1-\mu & 0 & 0 \\
				0 & 0 & 1-\mu & 0 \\
				2\mu e^{i\varphi} & 0 & 0 & 1+\mu
			\end{pmatrix},
		\end{aligned}
		\label{eq:rho0-2q}
	\end{equation}
	with $0 \le \mu \le 1$. Its eigenvalues are $(1+3\mu)/4$ and $(1-\mu)/4$ (triply degenerate), so the family is separable for $\mu \le 1/3$ and entangled for $\mu > 1/3$.
	
	With independent local baths, the probe evolves under the tensor-product CPTP map $\mathcal{E}_A \otimes \mathcal{E}_B$, which guarantees $\rho(t) \ge 0$ and $\Tr\rho(t) = 1$ across the closed domain $\mu \in [0,1]$, $\eta_A \in [0,1]$, $D_B \in [-1,1]$. Both local channels are covariant under computational-basis phase rotations $e^{i\varphi\ketbra{1}{1}}$, so imprinting $\varphi$ locally before or after the noise yields the same evolved state.
	
	Amplitude damping $\ket{1}_A \to \ket{0}_A$ on qubit~$A$ opens two competing population-transfer pathways. Relaxation $\ket{11} \to \ket{01}$ moves population out of the even-parity subspace $\mathcal{H}_{\mathrm{even}}$; for a mixed initial probe ($\mu < 1$), relaxation $\ket{10} \to \ket{00}$ moves population back. Meanwhile, only the off-diagonal coherence between $\ket{00}$ and $\ket{11}$ depends on $\varphi$. Carrying out the joint Kraus sum (Appendix~\ref{app:hybrid}) gives
	\begin{widetext}
		\begin{equation}
			\rho(t) = \frac{1}{4}
			\begin{pmatrix}
				2-(1-\mu)\eta_A & 0 & 0 & 2\mu G_A^* D_B e^{-i\varphi} \\
				0 & 2-(1+\mu)\eta_A & 0 & 0 \\
				0 & 0 & (1-\mu)\eta_A & 0 \\
				2\mu G_A D_B e^{i\varphi} & 0 & 0 & (1+\mu)\eta_A
			\end{pmatrix},
			\label{eq:rho-final-2q}
		\end{equation}
	\end{widetext}
	with sole off-diagonal coherence $w(t) \equiv \rho_{14}(t) = \tfrac{\mu}{2} G_A^*(t) D_B(t) e^{-i\varphi}$.
	
	\subsection{Preserved speed--coherence locking and block-population QFI law}\label{sec:two_qubit_QFI}
	
	Differentiating Eq.~\eqref{eq:rho-final-2q} with respect to $\varphi$ touches only the coherence pair $(w,w^*)$, so $\partial_\varphi\rho(t)$ has eigenvalues $\pm |w|, 0, 0$ and rank at most two (Appendix~\ref{app:hybrid}). Equations~\eqref{eq:TS-def}--\eqref{eq:Cl1-def} therefore preserve the single-qubit speed--coherence identity across the whole family $0 \le \mu \le 1$:
	\begin{equation}
		\TS_{AB} = \HSS_{AB} = \frac{1}{2}C_{l_1}^{(AB)} = |w| = \frac{\mu}{2}|G_A||D_B|.
		\label{eq:TS-HSS-C-2q}
	\end{equation}
	As before, $\TS_{AB} = \HSS_{AB}$ follows from $\operatorname{rank}(\partial_\varphi\rho) \le 2$ (Sec.~\ref{sec:quantities}), whereas $\TS_{AB} = \tfrac{1}{2}C_{l_1}^{(AB)}$ holds because only one off-diagonal pair is nonzero.
	
	To compute the QFI, note that Eq.~\eqref{eq:rho-final-2q} splits into a $\varphi$-independent diagonal block on $\mathcal{H}_{\mathrm{odd}}$ and the $2\times 2$ even-parity block on $\mathcal{H}_{\mathrm{even}}$,
	\begin{equation}
		\begin{gathered}
			\rho_{\mathrm{blk}} =
			\begin{pmatrix}
				a & w \\
				w^* & d
			\end{pmatrix}, \\
			a \equiv \rho_{11} = \frac{2-(1-\mu)\eta_A}{4}, \quad d \equiv \rho_{44} = \frac{(1+\mu)\eta_A}{4}.
		\end{gathered}
		\label{eq:rho-blk}
	\end{equation}
	Setting $L = 0$ on $\mathcal{H}_{\mathrm{odd}}$ reduces the SLD equation~\eqref{eq:SLD-QFI-def} to $\rho_{\mathrm{blk}}$. Unlike the single-qubit state~\eqref{eq:rho-1q}, whose two-level space has unit trace, the even-parity block carries the retained population
	\begin{equation}
		s \equiv a + d = \frac{1 + \mu\eta_A}{2} \in \left[\frac{1}{2}, 1\right].
		\label{eq:block-trace}
	\end{equation}
	Two effects place weight $1-s$ outside $\mathcal{H}_{\mathrm{even}}$: initial mixedness already gives $s(0) = (1+\mu)/2 < 1$ even at $\eta_A = 1$, and amplitude damping then shifts $s$ dynamically via the competing pathways $\ket{11}\to\ket{01}$ and $\ket{10}\to\ket{00}$.
	
	Since $s \ge 1/2$ never vanishes, the Hermitian block operator
	\begin{equation}
		\begin{gathered}
			L_{\mathrm{blk}} =
			\begin{pmatrix}
				0 & L_{14} \\
				L_{14}^* & 0
			\end{pmatrix}, \\
			L_{14} = -\frac{2iw}{s}, \qquad L_{14}^* = \frac{2iw^*}{s},
		\end{gathered}
		\label{eq:SLD-2q}
	\end{equation}
	solves $\{L_{\mathrm{blk}},\rho_{\mathrm{blk}}\} = 2\partial_\varphi\rho_{\mathrm{blk}}$ throughout the closed parameter domain, including the rank-deficient boundaries $\eta_A = 0$ and $\mu = |D_B| = 1$ (Appendix~\ref{app:hybrid}). Since $L_{\mathrm{blk}}^2 = (4|w|^2/s^2) I_{\mathrm{blk}}$ and $\Tr\rho_{\mathrm{blk}} = s$, Eq.~\eqref{eq:SLD-QFI-def} yields
	\begin{equation}
		\begin{split}
			F_Q^{(AB)} &= \frac{4|w|^2}{s} = \frac{2\mu^2\eta_A |D_B|^2}{1 + \mu\eta_A} \\
			&= \frac{8\TS_{AB}^2}{1 + \mu\eta_A},
		\end{split}
		\label{eq:FQ-2q}
	\end{equation}
	with finite QCRB $\delta\varphi \ge \sqrt{1+\mu\eta_A}/(2\sqrt{2M}\,\TS_{AB})$ whenever $F_Q^{(AB)} > 0$.
	
	Why does $1/s$ appear in $F_Q^{(AB)}$ while leaving $\TS_{AB}$ untouched? The trace speed equals $|w|$, the bare coherence amplitude of the full four-dimensional state. The even-parity block has total population $s$. After normalization, its conditional state carries coherence $w/s$ and fringe contrast $2|w|/s$, larger by $1/s$ than the contrast $2|w|$ across the full state. Whenever $\TS_{AB} > 0$, we have $\mu > 0$, $\eta_A > 0$, and $|D_B| > 0$, so $s \in (1/2, 1]$ and
	\begin{equation}
		\frac{F_Q^{(AB)}}{4\TS_{AB}^2} = \frac{2}{1 + \mu\eta_A} = \frac{1}{s} \in [1, 2), \quad \TS_{AB} > 0.
		\label{eq:FQ-ratio}
	\end{equation}
	The lower bound $1$ is reached at $\mu = \eta_A = 1$ (with $|D_B| > 0$), and the ratio strictly exceeds unity whenever $\mu\eta_A < 1$ ($1/2 < s < 1$). It approaches $2$ as $\mu\eta_A \to 0^+$ but never reaches this value while coherence survives; when $\TS_{AB} = 0$, both quantities vanish and the ratio is undefined.
	
	A larger ratio $1/s$ does not imply higher absolute precision. As checked in Appendix~\ref{app:hybrid}, $F_Q^{(AB)}$ is nondecreasing in both $\eta_A$ and $\mu$ at fixed remaining parameters, so the pure Bell probe retains the highest absolute QFI under identical channels. The factor $1/s$ instead quantifies the exact metrological gain available only to measurements that isolate the even-parity subspace. Section~\ref{sec:gen_block_law} traces Eq.~\eqref{eq:FQ-2q} to its general structural origin. Section~\ref{sec:two_qubit_meas} then determines which readouts can extract the full QFI.
	
	\subsection{General finite-dimensional block-population law and domain of validity}\label{sec:gen_block_law}
	Equation~\eqref{eq:FQ-2q} is not an artifact of the specific channels: it holds for any isolated two-level block in which only the relative phase varies, while the block populations, coherence magnitude, and complementary block remain phase independent. Let $\{\ket{u}, \ket{v}\}$ be an orthonormal pair spanning a two-dimensional subspace of a finite-dimensional Hilbert space $\mathcal{H} = \operatorname{span}\{\ket{u}, \ket{v}\} \oplus \mathcal{H}_\perp$, and consider a smooth family of density operators
	\begin{equation}
			\rho_\varphi =
			\begin{pmatrix}
				a & w_0\, e^{-i\Delta h\,\varphi} \\
				w_0^{*} e^{i\Delta h\,\varphi} & d
			\end{pmatrix}
			\oplus \, \rho_\perp.
			\label{eq:gen-block-state}
	\end{equation}
	The $2\times 2$ matrix in Eq.~\eqref{eq:gen-block-state} is the active block $\rho_{\mathrm{act}}$, expressed in the orthonormal basis $\{\ket{u}, \ket{v}\}$. Its populations obey $a, d \ge 0$ and sum to $s = a + d > 0$; the coherence amplitude obeys $|w_0|^2 \le ad$; and the complement block $\rho_\perp \ge 0$ carries the remaining population, $\Tr\rho_\perp = 1 - s$. The quantities $a$, $d$, $w_0$, $\rho_\perp$, and the real level spacing $\Delta h$ are all independent of $\varphi$. (When the parameter is imprinted by a unitary family $U_\varphi = e^{i\varphi H}$ whose eigenstates include $\ket{u}$ and $\ket{v}$, then $\Delta h = h_v - h_u$, but the matrix form~\eqref{eq:gen-block-state} itself requires no specific generator.) Define the Hermitian operator on the active block
	\begin{equation}
			\begin{split}
				X_\varphi &\equiv -i\, w_0\, e^{-i\Delta h\,\varphi}\ketbra{u}{v} \\
				&\quad + i\, w_0^{*} e^{i\Delta h\,\varphi}\ketbra{v}{u}.
			\end{split}
			\label{eq:gen-block-X}
	\end{equation}
	Then $\partial_\varphi\rho_\varphi = \Delta h\, X_\varphi \oplus 0$ has eigenvalues $\pm|\Delta h|\, |w_0|$ (with all remaining eigenvalues zero), so $\TS = \HSS = |\Delta h|\,|w_0|$ by Eqs.~\eqref{eq:TS-def} and~\eqref{eq:HSS-def} together with the rank-two equality condition of Sec.~\ref{sec:quantities}. Direct $2\times 2$ multiplication verifies the exact operator identities $\{X_\varphi, \rho_{\mathrm{act}}\} = s X_\varphi$ and $X_\varphi^2 = |w_0|^2 I_{\mathrm{act}}$, with $I_{\mathrm{act}}$ the identity on $\operatorname{span}\{\ket{u}, \ket{v}\}$. Consequently
	\begin{equation}
			L_\varphi = \frac{2\Delta h}{s}\, X_\varphi \oplus 0
			\label{eq:gen-block-SLD}
	\end{equation}
	solves $\{L_\varphi, \rho_\varphi\} = 2\,\partial_\varphi\rho_\varphi$ as an operator identity throughout the closed positivity domain, with no invertibility assumption on $\rho_{\mathrm{act}}$, including the rank-deficient boundaries $a = 0$, $d = 0$, and $|w_0|^2 = ad$. Since $L_\varphi^2 = [4(\Delta h)^2 |w_0|^2 / s^2]\,(I_{\mathrm{act}} \oplus 0)$ and $\Tr\rho_{\mathrm{act}} = s$,
	\begin{equation}
			\begin{split}
				F_Q[\rho_\varphi] &= \Tr\bigl(\rho_\varphi L_\varphi^2\bigr) \\
				&= \frac{4(\Delta h)^2 |w_0|^2}{s} = \frac{4\,\TS^2}{s}.
			\end{split}
			\label{eq:gen-block-QFI}
	\end{equation}
	Writing $\rho_{\mathrm{act}} = s\,\sigma_\varphi$ with the normalized conditional state $\sigma_\varphi$ makes the origin of the factor $1/s$ transparent: $F_Q[\rho_\varphi] = s\, F_Q[\sigma_\varphi]$ while $\TS[\rho_\varphi] = s\, \TS[\sigma_\varphi]$. The present family is the specialization $\ket{u} = \ket{00}$, $\ket{v} = \ket{11}$, $w_0 = \tfrac{\mu}{2} G_A^* D_B$, $\Delta h = 1$, and $\mathcal{H}_\perp = \mathcal{H}_{\mathrm{odd}}$ under the symmetric generator~\eqref{eq:sym-generator}. The factor $1/s$ doubles as a leakage rule: flagging leaked outcomes isolates the conditional state $\sigma_\varphi$ with conditional QFI $F_Q[\rho_\varphi]/s$, obtained with probability $s$; postselection adds no Fisher information per prepared probe, $s\,F_Q[\sigma_\varphi] = F_Q[\rho_\varphi]$, but keeps the leakage from diluting the active outcomes.
		
	Two qualifications keep the law sharp. First, the complement $\rho_\perp$ must be independent of $\varphi$ as an operator. Weakening this hypothesis to $\partial_\varphi\rho_\perp(\varphi_0) = 0$ at a single operating point leaves the pointwise SLD value~\eqref{eq:SLD-QFI-def} unchanged, but an eigenvalue of $\rho_\perp(\varphi)$ that vanishes quadratically at $\varphi_0$ creates a rank-change discontinuity: the continuous Bures-metric extension $\lim_{\varphi\to\varphi_0} F_Q(\varphi)$ acquires a finite extra contribution while $\TS$ and $\HSS$ remain unchanged~\cite{safranek2017discontinuities}. By contrast, all state families analyzed in this work have $\varphi$-independent rank, so the pointwise SLD and continuous Bures QFI coincide throughout. Second, the coherence relation $C_{l_1} = 2|w_0|$ requires an orthonormal basis extending $\{\ket{u}, \ket{v}\}$ in which $\rho_\perp$ is diagonal, so that the active coherence pair is the sole nonzero off-diagonal pair, as with $\rho_\perp = \rho_{\mathrm{odd}}$ in the computational basis. The locking $\TS = \tfrac{1}{2} C_{l_1}$ then additionally requires $|\Delta h| = 1$ whenever $w_0 \neq 0$. Speed--coherence locking is therefore both basis and scaling dependent and is not a consequence of the block structure~\eqref{eq:gen-block-state} alone.
		
	The block-population law~\eqref{eq:gen-block-QFI} follows solely from the isolated two-level phase-sensitive structure~\eqref{eq:gen-block-state}, not from the noise mechanism that produces it. The tight separable-measurement upper bound $F_{C,\max}^{\mathrm{SEP}} = 4\TS_{AB}^2$ derived in Sec.~\ref{sec:two_qubit_meas} and Appendix~\ref{app:hybrid} is of a different character: its proof uses the specific two-qubit structure of Eq.~\eqref{eq:rho-final-2q}, and it is not implied by Eq.~\eqref{eq:gen-block-QFI} alone. Table~\ref{tab:scope-summary} makes this division explicit. The top two rows record the general finite-dimensional law and its coherence-locking conditions, while the bottom two rows record the two-qubit measurement bound and the symmetric-encoding separable bound behind the operational tests of Secs.~\ref{sec:two_qubit_meas} and~\ref{sec:two_qubit_witness}.

	\begin{table*}[t]
		\caption{Domain of validity and required hypotheses for the general finite-dimensional block-population law and the two-qubit results. The top two rows hold for any finite-dimensional state with an isolated phase-carrying two-level block; row~3 is specific to the two-qubit hybrid family, and row~4 holds for every separable two-qubit state under the symmetric encoding.}
		\label{tab:scope-summary}
		\begin{ruledtabular}
			\begin{tabular}{@{}p{0.19\textwidth}p{0.20\textwidth}p{0.34\textwidth}p{0.17\textwidth}@{}}
				Result & Valid domain & Required hypotheses & Location \\
				\hline
				$F_Q = 4\,\TS^2/s$, $\TS = \HSS$ & Any finite-dimensional state~\eqref{eq:gen-block-state} with an isolated two-level block & Orthonormal $\{\ket{u}, \ket{v}\}$; $a$, $d$, $w_0$, $\rho_\perp$, and real $\Delta h$ strictly $\varphi$-independent; $s = a + d > 0$; normalizations~\eqref{eq:TS-def}, \eqref{eq:HSS-def} & Sec.~\ref{sec:gen_block_law}, Eq.~\eqref{eq:gen-block-QFI} \\
				$C_{l_1} = 2|w_0|$, $\TS = \tfrac{1}{2}C_{l_1}$ & State~\eqref{eq:gen-block-state} in a finite-dimensional orthonormal basis extending $\{\ket{u}, \ket{v}\}$ & $\rho_\perp$ diagonal in that basis; additionally $|\Delta h| = 1$ for $\TS = \tfrac{1}{2}C_{l_1}$ when $w_0 \neq 0$ & Sec.~\ref{sec:gen_block_law} \\
				$F_{C,\max}^{\mathrm{SEP}} = 4\,\TS_{AB}^2$ and joint-readout window & Two-qubit hybrid family~\eqref{eq:rho-final-2q} & Single copy; discrete-outcome separable POVMs and unassisted adaptive LOCC with a discrete final outcome set; real resonant $G_A$ and real $D_B$; symmetric local $H$~\eqref{eq:sym-generator} for the window & Eqs.~\eqref{eq:FC-SEP-max}, \eqref{eq:witness-window} \\
				$F_Q(\rho_{\mathrm{sep}}, H) \le 1/2$ & Any separable two-qubit state (generalizes to $N$-partite and $k$-producible bounds) & Unitary encoding by symmetric local $H$~\eqref{eq:sym-generator}; channel covariance under $H$ when witnessing evolved probes & Sec.~\ref{sec:two_qubit_witness}; Refs.~\cite{pezze2009entanglement,hyllus2012fisher,toth2012multipartite}
			\end{tabular}
		\end{ruledtabular}
	\end{table*}

\subsection{Bell-subspace versus separable and LOCC measurements}\label{sec:two_qubit_meas}
	
	We now compare the joint SLD-eigenbasis readout with separate-qubit strategies: first product equatorial projective measurements, then all single-copy separable and unassisted LOCC protocols. For real resonant $G_A$ and real $D_B$, set $c_0 \equiv \mu G_A D_B$, so $|c_0| = 2\TS_{AB}$ and $w = \tfrac{c_0}{2}e^{-i\varphi}$.
	
	\paragraph*{Joint Bell-subspace SLD measurement.} Consider the orthonormal four-outcome basis formed by the two entangled even-parity vectors
	\begin{equation}
		\ket{\Psi_\pm(\vartheta)} = \frac{\ket{00} \pm e^{i\vartheta}\ket{11}}{\sqrt{2}},
		\quad \vartheta \in [0,2\pi),
		\label{eq:Psi-Bell-basis}
	\end{equation}
	together with $\ket{01}$ and $\ket{10}$. At $\vartheta = \varphi + \pi/2$, this basis diagonalizes the SLD~\eqref{eq:SLD-2q} (Appendix~\ref{app:hybrid}). The odd-parity outcomes $p_{01} = \rho_{22}$ and $p_{10} = \rho_{33}$ carry no phase information, while the even-parity outcomes occur with probabilities
	\begin{equation}
		\begin{split}
			p_\pm^{\mathrm{Bell}}(\vartheta) &= \bra{\Psi_\pm(\vartheta)}\rho(t)\ket{\Psi_\pm(\vartheta)} \\
			&= \frac{s}{2}\left[1 \pm \frac{c_0}{s}\cos(\vartheta - \varphi)\right],
		\end{split}
		\label{eq:p-Bell-2q}
	\end{equation}
	where $|c_0| \le s$ throughout the parameter domain (Appendix~\ref{app:hybrid}). Evaluating Eq.~\eqref{eq:CFI-def} gives $F_C^{\mathrm{Bell}}(\varphi \pm \pi/2) = c_0^2/s = F_Q^{(AB)}$ locally at the operating phase (full CFI expression and boundary cases in Appendix~\ref{app:hybrid}). As in the single-qubit case, attaining $F_Q^{(AB)}$ for an unknown phase requires a preliminary coarse estimate and adaptive alignment of $\vartheta$.
	
	\paragraph*{Product local equatorial projective measurements.} Suppose instead that qubits~$A$ and $B$ are measured separately along equatorial ($xy$-plane) axes $\vartheta_A$ and $\vartheta_B$:
	\begin{equation}
		\begin{gathered}
			\Pi_{mn}^{\mathrm{loc}}(\vartheta_A,\vartheta_B) = \Pi_m^{(A)}(\vartheta_A) \otimes \Pi_n^{(B)}(\vartheta_B), \\
			m,n \in \{+1,-1\},
		\end{gathered}
		\label{eq:Pi-loc-2q}
	\end{equation}
	where $\Pi_m^{(S)}(\vartheta_S) = \tfrac{1}{2}(I_S + m\cos\vartheta_S\,\sigma_x^{(S)} + m\sin\vartheta_S\,\sigma_y^{(S)})$. Writing $\Theta \equiv \vartheta_A + \vartheta_B$, the four outcome probabilities are (Appendix~\ref{app:hybrid})
	\begin{equation}
		\begin{gathered}
			p_{++}^{\mathrm{loc}} = p_{--}^{\mathrm{loc}} = \frac{1}{4}\bigl[1 + c_0\cos(\Theta - \varphi)\bigr], \\
			p_{+-}^{\mathrm{loc}} = p_{-+}^{\mathrm{loc}} = \frac{1}{4}\bigl[1 - c_0\cos(\Theta - \varphi)\bigr].
		\end{gathered}
		\label{eq:p-loc-2q}
	\end{equation}
	Maximizing the resulting CFI over $\vartheta_A$ and $\vartheta_B$ (Appendix~\ref{app:hybrid}) yields the equatorial upper bound
	\begin{equation}
		\begin{split}
			F_{C,\max}^{\mathrm{loc}} &\equiv \max_{\vartheta_A,\vartheta_B} F_C^{\mathrm{loc}}(\vartheta_A,\vartheta_B) \\
			&= c_0^2 = \mu^2\eta_A |D_B|^2 = 4\TS_{AB}^2,
		\end{split}
		\label{eq:FC-loc-max}
	\end{equation}
	attained locally at $\vartheta_A + \vartheta_B = \varphi \pm \pi/2$ (boundary cases in Appendix~\ref{app:hybrid}). As for the Bell-subspace readout, saturating this bound for an unknown phase requires a preliminary coarse estimate and adaptive alignment of the angle sum $\vartheta_A + \vartheta_B$---the same parameter locality at the operating phase.
	
	\paragraph*{Tight upper bound for all single-copy separable and unassisted LOCC measurements.} The equatorial bound~\eqref{eq:FC-loc-max} is the exact limit for every single-copy separable POVM with discrete outcomes, including tilted Bloch axes and general nonprojective local effects (Appendix~\ref{app:hybrid}). Every multi-round adaptive LOCC protocol with a discrete final outcome set on a single probe pair without shared ancillary entanglement induces a separable POVM and obeys the same bound. Since the product equatorial measurement~\eqref{eq:Pi-loc-2q} attains $4\TS_{AB}^2$ locally at the operating phase, this bound is tight:
	\begin{equation}
		F_{C,\max}^{\mathrm{SEP}} = F_{C,\max}^{\mathrm{LOCC}} = F_{C,\max}^{\mathrm{loc}} = c_0^2 = 4\TS_{AB}^2.
		\label{eq:FC-SEP-max}
	\end{equation}
	Hereafter we call this single-copy separable and unassisted-LOCC limit $F_{C,\max}^{\mathrm{SEP}}$; collective measurements on multiple copies $\rho(t)^{\otimes M}$ and entanglement-assisted local protocols lie outside this class. Unassisted LOCC protocols form a proper subset of the separable class: a separable POVM need not be implementable by LOCC without further resources. The equal maxima in Eq.~\eqref{eq:FC-SEP-max} arise because the single-round product equatorial measurement---itself an LOCC protocol---already attains the bound proved over the larger separable class; a violation therefore rules out every discrete-outcome separable POVM, not only LOCC implementations.
	
	Combining Eqs.~\eqref{eq:FQ-2q} and \eqref{eq:FC-SEP-max} gives the exact operational separation
	\begin{equation}
		F_Q^{(AB)} = \frac{2}{1+\mu\eta_A}\,F_{C,\max}^{\mathrm{SEP}} = \frac{1}{s}\,F_{C,\max}^{\mathrm{SEP}}.
		\label{eq:ent-vs-loc-gap}
	\end{equation}
	Whenever $c_0 \neq 0$ and $s < 1$, the joint Bell-subspace measurement strictly beats every readout bounded by Eq.~\eqref{eq:FC-SEP-max}. Equations~\eqref{eq:p-Bell-2q} and \eqref{eq:p-loc-2q} expose the mechanism. Parity resolution diverts the $\varphi$-independent populations of $\ket{01}$ and $\ket{10}$ into separate outcomes, preserving the full normalized fringe contrast $|c_0|/s$ inside $\mathcal{H}_{\mathrm{even}}$. A separable readout instead mixes an equal phase-independent background from $\ket{01}$ and $\ket{10}$ into every outcome, diluting the contrast to $|c_0|$. When $c_0 = 0$, both limits vanish.
	
	The noiseless limit $\eta_A = |D_B| = 1$ makes contact with prior work. There, Eqs.~\eqref{eq:FQ-2q} and~\eqref{eq:FC-SEP-max} reduce to $F_Q^{(AB)} = 2\mu^2/(1+\mu)$ and $F_{C,\max}^{\mathrm{SEP}} = \mu^2$, with ratio $2/(1+\mu)$, recovering---up to the phase-encoding normalization convention---the coherent-versus-adaptive measurement advantage on noisy isotropic (Werner) probes established in Refs.~\cite{micadei2015coherent,piera2021experimental}. Beyond this special case, the present analysis proves a tight closed-form bound over the entire class of single-copy discrete-outcome separable POVMs rather than only for specific adaptive local strategies, and extends it analytically to asymmetric dynamical amplitude damping and classical pure dephasing, where competing relaxation pathways reshape the block population $s$. It further turns the bound into an operational, calibration-based witness of measurement nonseparability, valid even on unentangled probes, and identifies a strong-coupling revival window---demonstrated dynamically in Sec.~\ref{sec:two_qubit_dynamics}---that separates metrological entanglement from every bounded separable or LOCC readout. Recent work has charted when local measurements, alone or aided by classical communication, can saturate the quantum Cram\'er--Rao bound in qubit metrology~\cite{liu2025optimal}, and how probe-state symmetries yield optimal local measurements for structured families including graph states and stabilizer subspaces~\cite{liu2026quantum}. Those results identify when local readouts are already optimal; the present bound instead covers all single-copy discrete-outcome separable POVMs in closed form, stays tight precisely where asymmetric local noise breaks local optimality, and turns the resulting gap into a calibration-based witness of measurement nonseparability.
	
	Equation~\eqref{eq:ent-vs-loc-gap} has three direct operational consequences. First, it fixes the operational meaning of the trace speed: for general mixed states $4\,\TS^2$ merely lower-bounds the QFI, and exact evaluation calls for a measurement adapted to the phase derivative $\partial_\varphi\rho$~\cite{gessner2018statistical}; here two fixed local settings give $\TS_{AB}$ exactly (Sec.~\ref{sec:two_qubit_overlap}), and $4\,\TS_{AB}^2$ is the exact tight separable bound rather than a loose geometric estimate. Second, by the Peres--Horodecki criterion, $\rho_0(\varphi)$ is separable for $0 \le \mu \le 1/3$, and the local channel $\mathcal{E}_A \otimes \mathcal{E}_B$ keeps $\rho(t)$ separable at all times $t \ge 0$. Yet whenever $0 < \mu \le 1/3$ and coherence survives ($\TS_{AB} > 0$), we have $s \in (1/2, 2/3]$, giving a strict joint-measurement advantage on unentangled probes:
	\begin{equation}
		\frac{3}{2} \le \frac{F_Q^{(AB)}}{F_{C,\max}^{\mathrm{SEP}}} < 2,
		\qquad 0 < \mu \le \frac{1}{3},\ \TS_{AB} > 0,
		\label{eq:sep-probe-advantage}
	\end{equation}
	where the upper limit $2$ is approached as $\mu\eta_A \to 0^+$ without being reached at finite coherence. The advantage in Eq.~\eqref{eq:ent-vs-loc-gap} is therefore driven by \emph{measurement entanglement} rather than requiring entanglement in the probe state.
	
	Third, Eq.~\eqref{eq:FC-SEP-max} turns phase estimation on this probe family into an operational witness of measurement nonseparability. Take a readout acting on a calibrated probe from Eq.~\eqref{eq:rho-final-2q}; the probe may be unentangled ($0 < \mu \le 1/3$). Let $F_C^{\mathrm{obs}}$ denote its CFI, estimated from the accumulated outcome statistics with the statistical uncertainty under control. Three further requirements keep the test faithful: the effective POVM must be $\varphi$-independent, aside from a fixed local alignment set from a preliminary coarse phase estimate; the probe must be independently calibrated within that family; and every initially prepared probe must contribute---loss and no-click events included---so that $F_C^{\mathrm{obs}}$ is evaluated per prepared probe. A conditional value per detected event would void the test: even a purely local filter on one qubit, discarding failed runs with a $\varphi$-independent probability, is itself a separable operation, yet it can raise the conditional Fisher information per kept event above $4\TS_{AB}^2$, while the unconditional value per prepared probe still obeys Eq.~\eqref{eq:FC-SEP-max}. A statistically significant violation $F_C^{\mathrm{obs}} > 4\TS_{AB}^2$ then certifies that the effective POVM is nonseparable. The statement concerns the measurement action on the probe and does not assert that the detector hardware itself is entangled. The witness thereby offers a direct route to certifying a Bell-state analyzer or joint readout from calibrated separable inputs, without full detector tomography.
	
	\subsection{Metrological entanglement witness and the joint-readout window}\label{sec:two_qubit_witness}
	
	The witness of the preceding subsection certifies the measurement. A second and independent certification concerns the probe itself. The phase-encoded probe~\eqref{eq:rho0-2q} is generated equivalently by symmetric local phase imprinting $U_\varphi = e^{i\varphi H}$ with
	\begin{equation}
		H = \frac{1}{2}\bigl(\ketbra{1}{1}_A \otimes I_B + I_A \otimes \ketbra{1}{1}_B\bigr).
		\label{eq:sym-generator}
	\end{equation}
	Both local channels are covariant under the symmetric phase rotation generated by $H$, so the phase can be applied before or after the local noise. Each local term has eigenvalue spread $1/2$, so any pure single-qubit state has QFI at most $1/4$ under that term. By additivity on product states and convexity of the QFI, the standard metrological entanglement criterion gives $F_Q(\rho_{\mathrm{sep}}, H) \le 1/2$ for every separable two-qubit state~\cite{pezze2009entanglement}. For $N$ subsystems under an additive local generator, it generalizes to the multipartite separable and $k$-producible entanglement-depth bounds~\cite{hyllus2012fisher,toth2012multipartite}. Under this symmetric encoding, observing $F_Q^{(AB)} > 1/2$ therefore certifies metrologically useful entanglement in $\rho(t)$. The test is also operationally efficient: the classical Fisher information of any readout lower-bounds the QFI, so a statistically significant $F_C^{\mathrm{obs}} > 1/2$ from the outcome statistics of a single measurement setting certifies the entanglement without state tomography. The Bell-subspace readout, which attains the QFI locally at the operating phase, is one such setting.
	
	This state threshold and the measurement bound~\eqref{eq:FC-SEP-max} single out the operational window
	\begin{equation}
		\frac{s}{2} < c_0^2 \le \frac{1}{2},
		\label{eq:witness-window}
	\end{equation}
	in which $F_Q^{(AB)} > 1/2$ yet $F_{C,\max}^{\mathrm{SEP}} \le 1/2$. In this regime, the evolved state is metrologically entangled, yet every readout so bounded extracts a classical Fisher information at or below $1/2$. Only a joint readout unlocks that entanglement-enhanced Fisher information. For $\mu = 1$ and $|D_B| = 1$, Eq.~\eqref{eq:witness-window} covers $1/3 < \eta_A \le 1/2$; in the noiseless limit ($\eta_A = |D_B| = 1$), it covers $(1+\sqrt{17})/8 < \mu \le 1/\sqrt{2}$ ($\approx 0.640 < \mu \le 0.707$). We demonstrate this window dynamically at a strong-coupling revival in Sec.~\ref{sec:two_qubit_dynamics} (Fig.~\ref{fig:two_qubit}).
	
	\subsection{Bell-target overlap, trace-distance witness, and three-setting concurrence}\label{sec:two_qubit_overlap}
	
	Because $\TS_{AB}$ and $F_Q^{(AB)}$ depend only on the magnitudes $|G_A|$ and $|D_B|$, we define the \emph{Bell-target overlap} with the pure Bell vector $\ket{\Phi_\varphi^+}$ as $\mathcal{F}_\Phi(t) \equiv \bra{\Phi_\varphi^+}\rho(t)\ket{\Phi_\varphi^+}$. At $\mu = 1$, $\rho_0(\varphi)$ is pure and $\mathcal{F}_\Phi(t)$ equals the initial-state Uhlmann fidelity; for $\mu < 1$, it is the overlap with the pure target, not the mixed-state Uhlmann fidelity between $\rho(t)$ and $\rho_0(\varphi)$. For real resonant $G_A$ and real $D_B$, Eq.~\eqref{eq:rho-final-2q} yields
	\begin{equation}
		\begin{gathered}
			\mathcal{F}_\Phi(t) = \mathcal{F}_{\mathrm{deph},B}(t) + \frac{\mu}{2} G_A(t) D_B(t), \\
			\mathcal{F}_{\mathrm{deph},B}(t) \equiv \frac{1 + \mu\eta_A(t)}{4}.
		\end{gathered}
		\label{eq:FPhi-exact}
	\end{equation}
	Unlike the constant single-qubit baseline $F_{\mathrm{deph}}$, the dephased-qubit-$B$ baseline $\mathcal{F}_{\mathrm{deph},B}(t) = s(t)/2$ evolves in time through $\eta_A(t)$. Using Eq.~\eqref{eq:TS-HSS-C-2q}, the deviation from this moving baseline reads
	\begin{equation}
		\begin{split}
			\delta\mathcal{F}_\Phi(t) &\equiv \mathcal{F}_\Phi(t) - \mathcal{F}_{\mathrm{deph},B}(t) \\
			&= \operatorname{sgn}(G_A(t) D_B(t))\,\TS_{AB}(t).
		\end{split}
		\label{eq:deltaFPhi-TS}
	\end{equation}
	Relative to a calibrated phase reference fixing $\varphi$, and whenever $\mu > 0$ and $G_A(t)D_B(t) \neq 0$, $\delta\mathcal{F}_\Phi(t)$ detects the sign of the \emph{product} $G_A(t)D_B(t)$, though not the separate signs of $G_A$ and $D_B$. When $\delta\mathcal{F}_\Phi(t) < 0$, a single-qubit phase flip $I_A \otimes \sigma_z^{(B)}$ (or $\sigma_z^{(A)} \otimes I_B$) leaves all populations fixed, reverses the sign of $\rho_{14}$ and $\rho_{41}$, and restores the overlap to $\mathcal{F}_{\Phi,\mathrm{corr}}(t) = \mathcal{F}_{\mathrm{deph},B}(t) + \TS_{AB}(t)$ without entangling gates. As in the single-qubit benchmark, this local correction reverses only the deterministic $\pi$ phase inversion and does not restore lost coherence magnitude or population decay.
	
	Next, comparing two evolved states~\eqref{eq:rho-final-2q} sharing $\mu$ with phases separated by $\zeta \in (0,2\pi)$ preserves the trace-distance relation (Appendix~\ref{app:hybrid})
	\begin{equation}
		\begin{aligned}
			D_1\bigl(\rho(\varphi+\zeta; t), \rho(\varphi; t)\bigr) &= 2\TS_{AB}(t)\left|\sin\frac{\zeta}{2}\right|, \\
			\frac{d}{dt}D_1 &= 2\left|\sin\frac{\zeta}{2}\right|\partial_t\TS_{AB}(t),
		\end{aligned}
		\label{eq:D1-2q}
	\end{equation}
	away from simple sign-changing zeros of $G_A$ or $D_B$. Any interval with $\partial_t\TS_{AB}(t) > 0$ therefore serves as a sufficient---though not necessary---witness of CP-divisibility breaking for this phase-shifted pair (without distinguishing by itself which environment drives the revival). Moreover, $2\TS_{AB} = |c_0| = \sqrt{\langle\sigma_x^{(A)}\otimes\sigma_x^{(B)}\rangle^2 + \langle\sigma_x^{(A)}\otimes\sigma_y^{(B)}\rangle^2}$ follows from the equatorial Pauli correlations (Appendix~\ref{app:hybrid}), so two local correlation settings track $\TS_{AB}(t)$ without full state tomography.
	
	Finally, the same local correlations give a compact entanglement readout for this state family. Because $\rho(t)$ in Eq.~\eqref{eq:rho-final-2q} is an $X$ state with $\rho_{23} = 0$ and $|w| = \TS_{AB}$, Wootters's concurrence~\cite{wootters1998entanglement} simplifies to
	\begin{equation}
		\mathcal{C}[\rho(t)] = 2\max\!\left\{0, \TS_{AB}(t) - \sqrt{\rho_{22}(t)\rho_{33}(t)}\right\}.
		\label{eq:concurrence-2q}
	\end{equation}
	The trace speed $\TS_{AB}$ follows from the two equatorial settings $\sigma_x^{(A)}\otimes\sigma_x^{(B)}$ and $\sigma_x^{(A)}\otimes\sigma_y^{(B)}$, while $\rho_{22}$ and $\rho_{33}$ come from a computational-basis ($\sigma_z^{(A)}\otimes\sigma_z^{(B)}$) measurement. This setting measures both qubits locally in the computational basis and retains all four joint outcome probabilities $\{\rho_{11}, \rho_{22}, \rho_{33}, \rho_{44}\}$: a binary parity coarse graining of the same data would still fix $s$, but it could not separate $\rho_{22}$ from $\rho_{33}$ as the concurrence~\eqref{eq:concurrence-2q} requires. Three local Pauli-basis settings ($XX$, $XY$, and $ZZ$) therefore determine $\mathcal{C}[\rho(t)]$, against the nine standard product-Pauli settings of full two-qubit state tomography. The same three settings carry the metrological forecast: the two equatorial settings fix $\TS_{AB}$ and the separable bound, while the computational-basis setting fixes $s$ and hence the predicted QFI, the joint-readout gain, and membership in the window~\eqref{eq:witness-window}. Predicting the QFI from local settings does not attain it: extracting $F_Q^{(AB)}$ still requires the joint Bell-subspace readout. This three-setting reduction relies on the structure of the evolved family~\eqref{eq:rho-final-2q}---a single coherence with $\rho_{23} = 0$---and should not be extended to arbitrary $X$ states or to general two-qubit states.
	
	\section{Combined hybrid dynamics}\label{sec:two_qubit_dynamics}
	
	We now combine the hybrid relations of Sec.~\ref{sec:two_qubit_metrology} with the sign and zero structure of the two channels. We then demonstrate, in strong coupling, the joint-readout advantage and the dynamical realization of the witness window of Sec.~\ref{sec:two_qubit_witness}. In weak coupling ($2\gamma_{0A} \le \lambda_A$), $G_A(t) > 0$ decays monotonically. In strong coupling ($2\gamma_{0A} > \lambda_A$, or $2b_A > a_A$), Eq.~\eqref{eq:GA-osc} oscillates across its positive zeros (Appendix~\ref{app:channels}), staying strictly negative on alternating intervals between consecutive zeros.
	
	\subsection{Sign and zero structure across the three classical spectra}
	
	\paragraph*{RTN pairing.} With $D_B(t) = K(t)$, the two independent channels fall into four CP-divisibility regimes set by $2\gamma_{0A} \le \lambda_A$ on qubit~$A$ and $\gamma_{\mathrm{RTN}} \ge 2$ on qubit~$B$. Table~\ref{tab:rtn-regimes} summarizes the resulting sign of $\delta\mathcal{F}_\Phi(t)$ (for $\mu > 0$) and the zero set where $\TS_{AB}$ and $F_Q^{(AB)}$ vanish simultaneously. When both channels are non-CP-divisible, intervals where $G_A < 0$ and $K < 0$ simultaneously cancel the two $\pi$ phase inversions and return the overlap above its moving baseline $\mathcal{F}_{\mathrm{deph},B}$. Intervals where only one amplitude is negative pull it below the baseline.
	
	\begin{table*}[t]
		\caption{Sign behavior of the Bell-target overlap deviation $\delta\mathcal{F}_\Phi(t)$ (for $\mu > 0$) and common zero set of $\TS_{AB}$ and $F_Q^{(AB)}$ across the four CP-divisibility regimes of resonant Lorentzian damping paired with RTN ($D_B = K$). Positive zeros $t_m^{(A)}$ and $t_n$ are given by Eqs.~\eqref{eq:GA-zeros} and \eqref{eq:RTN-zeros} in Appendix~\ref{app:channels}.}
		\label{tab:rtn-regimes}
		\begin{ruledtabular}
			\begin{tabular}{llll}
				Qubit~$A$ ($G_A$) & Qubit~$B$ ($K$) & Sign of $\delta\mathcal{F}_\Phi(t)$ & Zero set of $\TS_{AB}, F_Q^{(AB)}$ \\
				\hline
				CP divisible & CP divisible & Always positive & None \\
				CP divisible & Non-CP-divisible & Follows $\operatorname{sgn}(K)$ & $\{t_n\}$ \\
				Non-CP-divisible & CP divisible & Follows $\operatorname{sgn}(G_A)$ & $\{t_m^{(A)}\}$ \\
				Non-CP-divisible & Non-CP-divisible & Follows $\operatorname{sgn}(G_A K)$ & $\{t_m^{(A)}\}\cup\{t_n\}$
			\end{tabular}
		\end{ruledtabular}
	\end{table*}
	
	\paragraph*{Colored-noise pairing.} Denote by $\delta\mathcal{F}_{\Phi,N_f}(\tau)$ the hybrid Bell-target overlap deviation for an $N_f$-fluctuator ensemble. Under Eq.~\eqref{eq:Omega-col}, $D_B(\tau) = [g_\alpha(\tau)]^{N_f}$ yields, for $\mu > 0$ and away from zeros of either amplitude,
	\begin{equation}
		\begin{split}
			\operatorname{sgn}\!\left(\delta\mathcal{F}_{\Phi,N_f}(\tau)\right)
			&= \operatorname{sgn}\!\bigl(G_A(\tau)\bigr) \\
			&\quad \times \bigl[\operatorname{sgn}\!\bigl(g_\alpha(\tau)\bigr)\bigr]^{N_f}.
		\end{split}
		\label{eq:colored-overlap-sign}
	\end{equation}
	For even $N_f$, $[g_\alpha]^{N_f} \ge 0$, so the sign of $\delta\mathcal{F}_{\Phi,N_f}(\tau)$ is fixed solely by $G_A$: in strong coupling ($2b_A > a_A$), negative lobes of $G_A$ pull the overlap strictly below its moving baseline wherever $g_\alpha \neq 0$. For odd $N_f$, both $G_A$ and $g_\alpha$ enter, so $G_A < 0$ alone does not fix the sign. Away from zeros of $G_A$, the hybrid QCRB likewise scales as $|g_\alpha(\tau)|^{-N_f}$ whenever $0 < |g_\alpha(\tau)| < 1$ and $\mu > 0$.
	
	\paragraph*{Static-disorder pairing.} Pairing $G_A(\tau)$ with $D_B(\tau) = \Gamma(\tau) = \sin(\Delta\tau)/(\Delta\tau)$ places the common zeros of $\TS_{AB}$, $F_Q^{(AB)}$, and $\delta\mathcal{F}_\Phi$ at the union of the zeros of $G_A$ [Eq.~\eqref{eq:GA-zeros}] and $\{n\pi/\Delta\}$.
	
	\subsection{Dynamical realization of the measurement advantage and witness window}\label{sec:two_qubit_fig4}
	
\begin{figure}[t]
		\centering
		\includegraphics[width=\columnwidth]{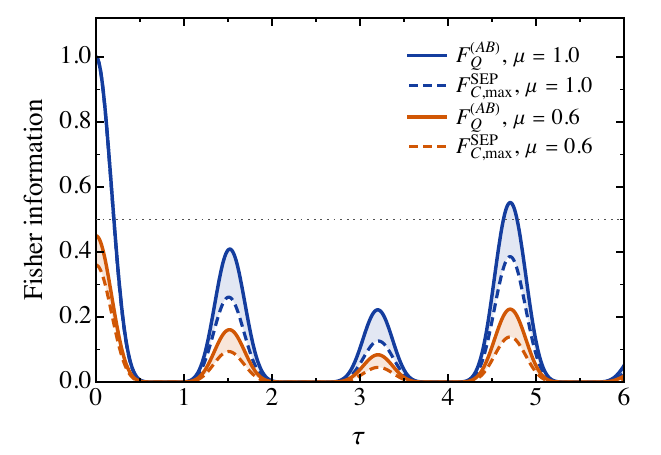}
		\caption{Hybrid QFI $F_Q^{(AB)}$ (solid) and tight single-copy discrete-outcome separable and unassisted-LOCC upper bound $F_{C,\max}^{\mathrm{SEP}} = F_{C,\max}^{\mathrm{LOCC}} = 4\TS_{AB}^2$ (dashed, saturated by product local equatorial projective measurements) versus dimensionless time $\tau = \lambda_B t$ for strong-coupling Lorentzian amplitude damping ($a_A = 0.2$, $b_A = 5.0$) paired with finite-band brown noise ($\alpha = 2$, $N_f = 4$, $[\gamma_1,\gamma_2] = [10^{-4},2]$), shown for $\mu = 1.0$ and $\mu = 0.6$. Shaded regions display the absolute operational gap~\eqref{eq:fig4-abs-gap}, and the dotted horizontal line marks the symmetric-encoding separable-probe bound $1/2$. At the strong revival peak near $\tau \approx 4.71$ for $\mu = 1.0$, $F_Q^{(AB)} \approx 0.55$ exceeds the bound $1/2$ while $F_{C,\max}^{\mathrm{SEP}} \approx 0.39$ remains below it: the evolved state is then metrologically entangled, yet only a joint readout can extract the entanglement-enhanced Fisher information [Eq.~\eqref{eq:witness-window}].}
		\label{fig:two_qubit}
	\end{figure}

	Figure~\ref{fig:two_qubit} displays the hybrid QFI $F_Q^{(AB)}$ and the tight separable upper bound $F_{C,\max}^{\mathrm{SEP}} = F_{C,\max}^{\mathrm{LOCC}} = 4\TS_{AB}^2$ for strong-coupling damping paired with finite-band brown noise at $\mu = 1.0$ and $\mu = 0.6$. The shaded bands show the absolute Fisher-information gap,
	\begin{equation}
		\begin{split}
			F_Q^{(AB)} - F_{C,\max}^{\mathrm{SEP}} &= \frac{1-\mu\eta_A}{1+\mu\eta_A}\,F_{C,\max}^{\mathrm{SEP}} \\
			&= \frac{1-s}{s}\,F_{C,\max}^{\mathrm{SEP}}.
		\end{split}
		\label{eq:fig4-abs-gap}
	\end{equation}
	
	Three features stand out in Fig.~\ref{fig:two_qubit}. First, both curves vanish together at every zero of $G_A$ or $D_B$, where no measurement extracts phase information. Second, comparing $\mu = 0.6$ and $\mu = 1.0$ contrasts static mixedness with dynamical damping. At $\tau = 0$ ($\eta_A(0) = 1$), the mixed probe already starts with a relative gap of $2/(1+\mu) = 1.25$ because $s(0) < 1$. The pure Bell probe instead starts with $F_Q^{(AB)}(0) = F_{C,\max}^{\mathrm{SEP}}(0) = 1$ and opens its gap dynamically as damping lowers $\eta_A(\tau)$. Although the mixed probe shows the larger ratio $1/s$, the pure Bell probe maintains strictly higher absolute QFI whenever $\eta_A|D_B| > 0$. Third, the ratio $1/s$ cancels $D_B$ identically, but the shaded absolute gap~\eqref{eq:fig4-abs-gap} remains modulated by both channels. The time dependence of $1/s(\tau)$ slightly shifts the local maxima of $F_Q^{(AB)}$ relative to those of $F_{C,\max}^{\mathrm{SEP}}$.
	
	Figure~\ref{fig:two_qubit} thereby realizes the witness window~\eqref{eq:witness-window} of Sec.~\ref{sec:two_qubit_witness} dynamically. At the main revival peak near $\tau \approx 4.71$ for $\mu = 1.0$, $F_{C,\max}^{\mathrm{SEP}} \approx 0.39 < 1/2 < 0.55 \approx F_Q^{(AB)}$. The evolved probe has crossed the metrological-entanglement threshold of the symmetric encoding, while every readout bounded by $F_{C,\max}^{\mathrm{SEP}}$ extracts a Fisher information at or below $1/2$: an experimentalist using only such readouts could wrongly conclude that the noise had destroyed the quantum advantage. The joint Bell-subspace readout recovers the revived, entanglement-enhanced Fisher information.
	
	\section{Conclusions}\label{sec:conclusions}
	
	We have traced noisy phase estimation from one qubit to a hybrid two-qubit sensor. For an initially pure qubit under pure dephasing, the quantum Fisher information equals four times the squared trace speed. In the hybrid probe, initial mixedness combines with zero-temperature resonant Lorentzian amplitude damping on one qubit and independent classical pure dephasing on the other, leaving a fraction of the population in the phase-carrying pair. More generally, any finite-dimensional probe, single system or multipartite, in which only the relative phase of two isolated levels varies---populations, coherence magnitude, and complement phase independent---has a quantum Fisher information of four times the squared trace speed over the pair's population (Sec.~\ref{sec:gen_block_law}; Table~\ref{tab:scope-summary}).
	
	For the two-qubit family we also proved a tight measurement limit: every single-copy separable measurement and every unassisted adaptive local protocol on one probe pair, each with discrete outcomes, extracts a classical Fisher information no greater than four times the squared trace speed. Product equatorial readouts attain the limit; a joint Bell-subspace readout attains the full quantum Fisher information locally at the operating phase---the limit times the inverse of the retained fraction, strictly more when coherence survives in a partially emptied block. The advantage survives on separable probes. A calibrated separable probe showing a statistically significant excess over the limit certifies a nonseparable effective measurement, without detector tomography.
	
	Independently, the symmetric local phase encoding bounds every separable two-qubit state by a quantum Fisher information of $1/2$~\cite{pezze2009entanglement}, so an evolved probe exceeding this bound is metrologically entangled. The two criteria single out a window: the probe is more sensitive than any separable state, while every single-copy separable and unassisted local readout with discrete outcomes stays at or below the separable-state limit. We demonstrated this regime at the strong-coupling revival peak, where a nonseparable readout is required to exceed the separable-state limit and the joint Bell-subspace measurement attains the full enhanced sensitivity (Fig.~\ref{fig:two_qubit}).
	
Within this single-coherence family, three local Pauli settings---two equatorial, one computational-basis with all four joint outcomes---determine the concurrence and predict both precision limits and the joint-readout gain, though attaining the quantum limit still requires the joint readout. A rising trace speed suffices to witness noise memory as a failure of completely positive divisibility. Meanwhile, the phase-referenced Bell-target overlap reveals the sign of the channels' combined effect, so a single local phase flip reverses deterministic phase inversions without restoring lost coherence or population. The block-population precision law holds in any finite dimension. By contrast, the tight measurement bound applies to single-copy discrete-outcome readouts on this two-qubit family, and the few-setting diagnostics rely on its single-coherence structure.
	
	Extending the separable-measurement bound to broader two-qubit state families, higher local dimensions, multiple copies, and entanglement-assisted protocols is a natural next step. Probe entanglement and readout nonseparability are distinct resources, and trace speed with population tracking certifies both compactly in noisy quantum metrology.

\begin{acknowledgments}
	H.R.J. acknowledges financial support from the Ministry of Science, Research and Technology of Iran and Jahrom University. 
\end{acknowledgments}

	\section*{Competing interests}

The authors declare no competing interests.

\section*{Data availability}

No experimental data were generated or analyzed in this study. The numerical scripts used to generate the figures are available from the corresponding author upon reasonable request.

	\appendix
	
	\section{Statistical-speed inequality and single-qubit derivations}\label{app:single}
	
	\subsection{Spectral proof of $\HSS \le \TS$ and SLD support--kernel structure}
	
	For any differentiable state family on a finite-dimensional Hilbert space, the sharp rank-dependent bounds relating trace and Hilbert--Schmidt norms (including $\HSS \le \TS$ and the $\operatorname{rank}(\partial_\varphi\rho) \le 2$ equality condition) are proved in the preprint Ref.~\cite{jahromi2026ratio}; we include a short spectral proof below for completeness.
	
	Because $\Tr\rho(\varphi) = 1$, the Hermitian phase derivative $X \equiv \partial_\varphi\rho(\varphi)$ is traceless. Denote its eigenvalues by $\{\lambda_k\}$ and define the positive spectral weight
	\begin{equation}
		\Lambda_+ \equiv \sum_{\lambda_i > 0} \lambda_i = \sum_{\lambda_j < 0} |\lambda_j|,
		\label{eq:splus-def}
	\end{equation}
	where equality of the two sums follows from $\Tr X = 0$. The trace norm in Eq.~\eqref{eq:TS-def} therefore gives $\TS = \Lambda_+$. Nonnegativity of each summand yields
	\begin{equation}
		\begin{gathered}
			\sum_{\lambda_i > 0} \lambda_i^2 \le \left(\sum_{\lambda_i > 0} \lambda_i\right)^2 = \Lambda_+^2, \\
			\sum_{\lambda_j < 0} \lambda_j^2 \le \left(\sum_{\lambda_j < 0} |\lambda_j|\right)^2 = \Lambda_+^2.
		\end{gathered}
		\label{eq:sector-ineqs}
	\end{equation}
	Adding these two inequalities and substituting into Eq.~\eqref{eq:HSS-def} gives
	\begin{equation}
		\begin{split}
			\HSS^2 &= \tfrac{1}{2}\Tr(X^2) = \tfrac{1}{2}\Bigl(\sum_{\lambda_i > 0} \lambda_i^2 + \sum_{\lambda_j < 0} \lambda_j^2\Bigr) \\
			&\le \Lambda_+^2 = \TS^2.
		\end{split}
		\label{eq:HSS-TS-bound}
	\end{equation}
	Equality holds in both bounds of Eq.~\eqref{eq:sector-ineqs} if and only if each sign sector contains at most one nonzero eigenvalue. Since $\Tr X = 0$, this holds if and only if $\operatorname{rank}(X) \le 2$, including the rank-zero case $X = 0$.
	
	For the QFI calculations at rank-deficient state boundaries below and in Appendix~\ref{app:hybrid}, let $P_{\mathcal{S}}$ and $P_{\mathcal{K}}$ be the orthogonal projectors onto the support $\mathcal{S} = \operatorname{supp}[\rho(\varphi)]$ and kernel $\mathcal{K} = \ker[\rho(\varphi)]$. Projecting the SLD equation~\eqref{eq:SLD-QFI-def} onto $\mathcal{S}$ and $\mathcal{K}$ gives $P_{\mathcal{S}}\rho L P_{\mathcal{K}} = 2 P_{\mathcal{S}}(\partial_\varphi\rho)P_{\mathcal{K}}$ (and its adjoint). Matrix elements of $L(\varphi)$ connecting $\mathcal{S}$ to $\mathcal{K}$ are thus generally fixed by Eq.~\eqref{eq:SLD-QFI-def} and can contribute $\Tr[\rho P_{\mathcal{S}} L P_{\mathcal{K}} L P_{\mathcal{S}}]$ to $F_Q(\varphi) = \Tr[\rho(\varphi) L(\varphi)^2]$. By contrast, $P_{\mathcal{K}}\{L,\rho\}P_{\mathcal{K}} = 0$ leaves the kernel-to-kernel block $P_{\mathcal{K}} L P_{\mathcal{K}}$ undetermined, and $\rho P_{\mathcal{K}} = 0$ ensures that this block drops out of $F_Q(\varphi)$.
	
	\subsection{Single-qubit channel action, phase derivative, SLD, CFI, and trace distance}
	
	From the Kraus operators~\eqref{eq:EB-Kraus}, the real pure-dephasing map $\mathcal{E}_B$ acts on the computational-basis matrix units of $\mathcal{H}_B$ as
	\begin{align}
		\mathcal{E}_B(\ketbra{0}{0}) &= \ketbra{0}{0}, &
		\mathcal{E}_B(\ketbra{1}{1}) &= \ketbra{1}{1}, \nonumber\\
		\mathcal{E}_B(\ketbra{0}{1}) &= D_B\ketbra{0}{1}, &
		\mathcal{E}_B(\ketbra{1}{0}) &= D_B\ketbra{1}{0}.
		\label{eq:EB-action}
	\end{align}
	Applying Eq.~\eqref{eq:EB-action} to $\ketbra{\psi_0}{\psi_0}$ from Eq.~\eqref{eq:psi0-1q} produces Eq.~\eqref{eq:rho-1q}, whose determinant $\det\rho_{D_B} = \tfrac{1}{4}\sin^2\theta(1-D_B^2) \ge 0$ vanishes only at the pure boundaries $|D_B| = 1$ or $\sin\theta = 0$. Differentiating Eq.~\eqref{eq:rho-1q} with respect to $\varphi$ yields
	\begin{equation}
		\partial_\varphi\rho_{D_B} =
		\begin{pmatrix}
			0 & -i\tfrac{1}{2}\sin\theta\,e^{-i\varphi}D_B \\[2pt]
			i\tfrac{1}{2}\sin\theta\,e^{i\varphi}D_B & 0
		\end{pmatrix}.
		\label{eq:drho-1q}
	\end{equation}
	Because $(\partial_\varphi\rho_{D_B})^2 = (\tfrac{1}{2}\sin\theta\,D_B)^2 I_2$, the eigenvalues of $\partial_\varphi\rho_{D_B}$ are $\pm\tfrac{1}{2}\sin\theta\,|D_B|$, giving rank two whenever $\sin\theta\,|D_B| > 0$ and rank zero otherwise. Substituting into Eqs.~\eqref{eq:TS-def}--\eqref{eq:Cl1-def} immediately yields Eq.~\eqref{eq:speed-coh-1q}.
	
	To verify the single-qubit QFI~\eqref{eq:FQ-TS-1q}, define the signed transverse coherence amplitude $r \equiv \sin\theta\,D_B$ and consider the off-diagonal Hermitian operator
	\begin{equation}
		L =
		\begin{pmatrix}
			0 & -i r e^{-i\varphi} \\
			i r e^{i\varphi} & 0
		\end{pmatrix}
		= r\,(-\sin\varphi\,\sigma_x + \cos\varphi\,\sigma_y).
		\label{eq:SLD-1q}
	\end{equation}
	The diagonal entries of $L\rho_{D_B} + \rho_{D_B}L$ cancel identically, while the off-diagonal entries are
	\begin{align}
		(L\rho_{D_B}+\rho_{D_B}L)_{12}
		&= -i r e^{-i\varphi}\left[\cos^2\frac{\theta}{2}+\sin^2\frac{\theta}{2}\right] \nonumber\\
		&\quad= -i r e^{-i\varphi}, \nonumber\\
		(L\rho_{D_B}+\rho_{D_B}L)_{21}
		&= i r e^{i\varphi}\left[\cos^2\frac{\theta}{2}+\sin^2\frac{\theta}{2}\right] \nonumber\\
		&\quad= i r e^{i\varphi},
		\label{eq:SLD-check-1q}
	\end{align}
	matching $2\partial_\varphi\rho_{D_B}$ from Eq.~\eqref{eq:drho-1q}. Equation~\eqref{eq:SLD-1q} is therefore a valid Hermitian SLD across the entire closed domain $\theta \in [0,\pi]$ and $D_B \in [-1,1]$, including the rank-one pure boundary $|D_B| = 1$ (where any freedom inside $\ker(\rho_{D_B})$ leaves $F_Q$ unaffected). Since $L^2 = r^2 I_2$, Eq.~\eqref{eq:SLD-QFI-def} gives $F_Q(\varphi) = r^2 = \sin^2\theta\,D_B^2$, proving Eq.~\eqref{eq:FQ-TS-1q}.
	
	For the equatorial projective measurement $\Pi_\pm(\vartheta) = \tfrac{1}{2}(I_2 \pm \cos\vartheta\,\sigma_x \pm \sin\vartheta\,\sigma_y)$, the outcome probabilities are $p_\pm(\vartheta) = \Tr[\rho_{D_B}\Pi_\pm(\vartheta)] = \tfrac{1}{2}[1 \pm r\cos(\vartheta-\varphi)]$, with $\partial_\varphi p_\pm(\vartheta) = \pm\tfrac{1}{2}r\sin(\vartheta-\varphi)$. Substituting into Eq.~\eqref{eq:CFI-def} gives
	\begin{equation}
		F_C(\vartheta) = \frac{r^2\sin^2(\vartheta-\varphi)}{1 - r^2\cos^2(\vartheta-\varphi)}.
		\label{eq:FC-1q}
	\end{equation}
	For $0 < |r| < 1$, the SLD eigenbasis $\vartheta = \varphi \pm \pi/2$ uniquely attains $F_C = r^2 = F_Q$ locally at the operating phase, independent of $\theta$, $D_B$, and time in the phase-compensated frame. At the pure boundary $|r| = 1$, Eq.~\eqref{eq:FC-1q} yields $F_C = 1$ for every regular direction ($\vartheta - \varphi \notin \pi\mathbb{Z}$). At the singular directions $\vartheta - \varphi = n\pi$ ($n \in \mathbb{Z}$), one outcome has a quadratic zero ($p = \partial_\varphi p = 0$ with $\partial_\varphi^2 p \neq 0$): the literal $p > 0$ sum in Eq.~\eqref{eq:CFI-def} omits that term, whereas taking the limit $\vartheta - \varphi \to n\pi$ ($n \in \mathbb{Z}$) gives $1$. For $r = 0$, $F_C = 0$ identically.
	
	Finally, for two states~\eqref{eq:rho-1q} sharing $\theta$ with phases separated by $\zeta \in (0,2\pi)$, the difference $\rho_{D_B}(\varphi+\zeta) - \rho_{D_B}(\varphi)$ is purely off-diagonal with upper-right entry $\tfrac{1}{2}\sin\theta\,D_B e^{-i\varphi}(e^{-i\zeta}-1)$ of modulus $\sin\theta\,|D_B|\,|\sin(\zeta/2)| = 2\TS\,|\sin(\zeta/2)|$. Its eigenvalues are $\pm 2\TS\,|\sin(\zeta/2)|$, yielding Eq.~\eqref{eq:D1-1q} away from simple sign-changing zeros of $D_B(t)$.
	
	\section{Hybrid-state evolution, QFI, and measurement derivations}\label{app:hybrid}
	
	\subsection{Joint Kraus evolution of the isotropic Bell-diagonal probe}
	
	From Eq.~\eqref{eq:KA-Kraus}, the resonant amplitude-damping channel $\mathcal{E}_A$ acts on the basis matrix units of $\mathcal{H}_A$ as
	\begin{align}
		\mathcal{E}_A(\ketbra{0}{0}) &= \ketbra{0}{0}, \nonumber\\
		\mathcal{E}_A(\ketbra{1}{1}) &= (1 - \eta_A)\ketbra{0}{0} + \eta_A\ketbra{1}{1}, \nonumber\\
		\mathcal{E}_A(\ketbra{0}{1}) &= G_A^*\ketbra{0}{1}, \nonumber\\
		\mathcal{E}_A(\ketbra{1}{0}) &= G_A\ketbra{1}{0}.
		\label{eq:EA-action}
	\end{align}
	Because the local environments are independent, the composite evolution $\mathcal{E}_{AB} = \mathcal{E}_A \otimes \mathcal{E}_B$ is generated by the four Kraus operators $M_{ij} = W_i^{(A)} \otimes E_j^{(B)}$ ($i,j \in \{0,1\}$):
	\begin{equation}
		\rho(t) = \sum_{i,j=0}^{1} M_{ij}(t)\,\rho_0(\varphi)\,M_{ij}^\dagger(t).
		\label{eq:joint-Kraus-sum}
	\end{equation}
	Applying Eqs.~\eqref{eq:EB-action} and \eqref{eq:EA-action} factor by factor to the nonzero matrix units of $\rho_0(\varphi)$ in Eq.~\eqref{eq:rho0-2q} leaves $\ketbra{00}{00}$ and $\ketbra{01}{01}$ invariant and maps the remaining entries according to
	\begin{align}
		\ketbra{10}{10} &\longmapsto (1-\eta_A)\ketbra{00}{00} + \eta_A\ketbra{10}{10}, \nonumber\\
		\ketbra{11}{11} &\longmapsto (1-\eta_A)\ketbra{01}{01} + \eta_A\ketbra{11}{11}, \nonumber\\
		\ketbra{00}{11} &\longmapsto G_A^*(t) D_B(t)\ketbra{00}{11}, \nonumber\\
		\ketbra{11}{00} &\longmapsto G_A(t) D_B(t)\ketbra{11}{00}.
		\label{eq:dyad-map}
	\end{align}
	Collecting the diagonal coefficients of Eq.~\eqref{eq:rho0-2q} under Eq.~\eqref{eq:dyad-map} gives
	\begin{align}
		\rho_{11}(t) &= \frac{1+\mu}{4} + \frac{(1-\mu)(1-\eta_A)}{4} \nonumber\\
		&= \frac{2 - (1-\mu)\eta_A}{4}, \nonumber\\
		\rho_{22}(t) &= \frac{1-\mu}{4} + \frac{(1+\mu)(1-\eta_A)}{4} \nonumber\\
		&= \frac{2 - (1+\mu)\eta_A}{4}, \nonumber\\
		\rho_{33}(t) &= \frac{(1-\mu)\eta_A}{4}, \qquad
		\rho_{44}(t) = \frac{(1+\mu)\eta_A}{4},
		\label{eq:rho-diag-2q}
	\end{align}
	while the sole off-diagonal coherence pair is
	\begin{equation}
		w(t) \equiv \rho_{14}(t) = \frac{\mu}{2} G_A^*(t) D_B(t) e^{-i\varphi},
		\quad \rho_{41}(t) = w^*(t).
		\label{eq:rho-off-2q}
	\end{equation}
	Assembling Eqs.~\eqref{eq:rho-diag-2q} and \eqref{eq:rho-off-2q} yields Eq.~\eqref{eq:rho-final-2q}.
	
	\subsection{Phase derivative, hybrid SLD verification, and fixed-parameter monotonicity}
	
	Differentiating Eq.~\eqref{eq:rho-final-2q} with respect to $\varphi$ leaves only two nonzero entries:
	\begin{equation}
		\partial_\varphi\rho(t) =
		\begin{pmatrix}
			0 & 0 & 0 & -iw \\
			0 & 0 & 0 & 0 \\
			0 & 0 & 0 & 0 \\
			iw^* & 0 & 0 & 0
		\end{pmatrix},
		\label{eq:drho-2q}
	\end{equation}
	whose eigenvalues are $+|w|$, $-|w|$, $0$, and $0$. Thus $\operatorname{rank}(\partial_\varphi\rho) \le 2$ (rank two for $w \neq 0$, rank zero for $w = 0$), which gives Eq.~\eqref{eq:TS-HSS-C-2q}.
	
	On the even-parity block $\rho_{\mathrm{blk}}$ of Eq.~\eqref{eq:rho-blk} with trace $s = a + d = (1+\mu\eta_A)/2 \ge 1/2$, direct multiplication with $L_{\mathrm{blk}}$ from Eq.~\eqref{eq:SLD-2q} gives
	\begin{align}
		L_{\mathrm{blk}}\rho_{\mathrm{blk}} + \rho_{\mathrm{blk}}L_{\mathrm{blk}}
		&= \begin{pmatrix}
			-\tfrac{2i|w|^2}{s} & -\tfrac{2iw d}{s} \\
			\tfrac{2iw^* a}{s} & \tfrac{2i|w|^2}{s}
		\end{pmatrix} \nonumber\\
		&\quad + \begin{pmatrix}
			\tfrac{2i|w|^2}{s} & -\tfrac{2iw a}{s} \\
			\tfrac{2iw^* d}{s} & -\tfrac{2i|w|^2}{s}
		\end{pmatrix} \nonumber\\
		&= \begin{pmatrix}
			0 & -2iw \\
			2iw^* & 0
		\end{pmatrix}
		= 2\partial_\varphi\rho_{\mathrm{blk}},
		\label{eq:SLD-check-2q}
	\end{align}
	since $(a+d)/s = 1$. Extending $L$ by zero on $\mathcal{H}_{\mathrm{odd}}$ therefore satisfies $\partial_\varphi\rho = \tfrac{1}{2}\{L,\rho\}$ throughout the closed domain $\mu \in [0,1]$, $\eta_A \in [0,1]$, and $D_B \in [-1,1]$, including the rank-deficient boundaries $\eta_A = 0$ and $\mu = |D_B| = 1$. By the support--kernel qualification of Appendix~\ref{app:single}, any undetermined block of $L$ inside $\ker(\rho)$ does not affect $F_Q^{(AB)}$. Since $L_{\mathrm{blk}}^2 = (4|w|^2/s^2) I_{\mathrm{blk}}$, Eq.~\eqref{eq:SLD-QFI-def} gives $F_Q^{(AB)} = \Tr[\rho_{\mathrm{blk}} L_{\mathrm{blk}}^2] = (a+d)\cdot 4|w|^2/s^2 = 4|w|^2/s$, proving Eq.~\eqref{eq:FQ-2q}.
	
	Differentiating Eq.~\eqref{eq:FQ-2q} on the closed domain $(\mu,\eta_A,D_B) \in [0,1]\times[0,1]\times[-1,1]$ yields
	\begin{equation}
		\begin{gathered}
			\frac{\partial F_Q^{(AB)}}{\partial \eta_A} = \frac{2\mu^2 |D_B|^2}{(1+\mu\eta_A)^2} \ge 0, \\
			\frac{\partial F_Q^{(AB)}}{\partial \mu} = \frac{2\mu\eta_A |D_B|^2(2+\mu\eta_A)}{(1+\mu\eta_A)^2} \ge 0.
		\end{gathered}
		\label{eq:FQ-monotonicity}
	\end{equation}
	The first derivative is strictly positive if and only if $\mu > 0$ and $|D_B| > 0$; the second is strictly positive if and only if $\mu > 0$, $\eta_A > 0$, and $|D_B| > 0$. Thus $F_Q^{(AB)}$ is nondecreasing in $\eta_A$ and $\mu$ at fixed remaining parameters.
	
	\subsection{Bell-subspace and product local equatorial CFI derivations}
	
	For real $G_A$ and $D_B$, write $c_0 \equiv \mu G_A D_B$ so $w = \tfrac{c_0}{2}e^{-i\varphi}$ and $L_{14} = -(ic_0/s)e^{-i\varphi}$. Applying $L = L_{14}\ketbra{00}{11} + L_{14}^*\ketbra{11}{00}$ to the four-state Bell-subspace basis~\eqref{eq:Psi-Bell-basis} at $\vartheta = \varphi + \pi/2$ ($e^{i\vartheta} = i e^{i\varphi}$) and to $\ket{01}, \ket{10}$ yields
	\begin{equation}
		\begin{gathered}
			L\ket{\Psi_\pm(\varphi+\pi/2)} = \pm\frac{c_0}{s}\ket{\Psi_\pm(\varphi+\pi/2)}, \\
			L\ket{01} = L\ket{10} = 0,
		\end{gathered}
		\label{eq:SLD-eig-2q}
	\end{equation}
	confirming that this basis diagonalizes $L$. Evaluating $\bra{\Psi_\pm(\vartheta)}\rho(t)\ket{\Psi_\pm(\vartheta)}$ from Eq.~\eqref{eq:rho-final-2q} gives $\tfrac{1}{2}[a + d \pm (w e^{i\vartheta} + w^* e^{-i\vartheta})]$, which reduces to Eq.~\eqref{eq:p-Bell-2q} via $a + d = s$ and $w e^{i\vartheta} + w^* e^{-i\vartheta} = c_0\cos(\vartheta-\varphi)$. Moreover, $|c_0| \le s$ holds everywhere because
	\begin{equation}
		\begin{split}
			s - |c_0| &= \frac{1}{2}\bigl[(1-\mu) + \mu(1-\sqrt{\eta_A})^2\bigr] \\
			&\quad + \mu\sqrt{\eta_A}(1-|D_B|) \ge 0,
		\end{split}
		\label{eq:s-minus-c0}
	\end{equation}
	with equality if and only if $\mu = \eta_A = |D_B| = 1$. Since $p_{01} = \rho_{22}$ and $p_{10} = \rho_{33}$ are independent of $\varphi$, substituting Eq.~\eqref{eq:p-Bell-2q} and $\partial_\varphi p_\pm^{\mathrm{Bell}}(\vartheta) = \pm\tfrac{c_0}{2}\sin(\vartheta-\varphi)$ into Eq.~\eqref{eq:CFI-def} gives
	\begin{equation}
		F_C^{\mathrm{Bell}}(\vartheta)
		= \frac{c_0^2\sin^2(\vartheta-\varphi)}{s\bigl[1 - (c_0/s)^2\cos^2(\vartheta-\varphi)\bigr]}.
		\label{eq:FC-Bell-2q}
	\end{equation}
	At $\vartheta = \varphi \pm \pi/2$, Eq.~\eqref{eq:FC-Bell-2q} attains $c_0^2/s = F_Q^{(AB)}$ (uniquely for $0 < |c_0| < s$). At the pure noiseless boundary $|c_0| = s = 1$, every regular direction $\vartheta - \varphi \notin \pi\mathbb{Z}$ gives $F_C^{\mathrm{Bell}} = 1$, while singular directions $\vartheta - \varphi = n\pi$ ($n \in \mathbb{Z}$) follow the limiting convention of Appendix~\ref{app:single}.
	
	For the product local equatorial projectors~\eqref{eq:Pi-loc-2q}, direct evaluation on Eq.~\eqref{eq:rho-final-2q} shows that all single-qubit transverse expectations vanish, $\langle\sigma_{x,y}^{(A)}\otimes I_B\rangle = \langle I_A\otimes\sigma_{x,y}^{(B)}\rangle = 0$, whereas the equatorial two-qubit correlations read
	\begin{align}
		\langle \sigma_x^{(A)} \otimes \sigma_x^{(B)} \rangle &= -\langle \sigma_y^{(A)} \otimes \sigma_y^{(B)} \rangle \nonumber\\
		&= c_0\cos\varphi, \nonumber\\
		\langle \sigma_x^{(A)} \otimes \sigma_y^{(B)} \rangle &= \langle \sigma_y^{(A)} \otimes \sigma_x^{(B)} \rangle \nonumber\\
		&= c_0\sin\varphi.
		\label{eq:Pauli-corr-2q}
	\end{align}
	Expanding $\Tr[\rho(t)\Pi_{mn}^{\mathrm{loc}}(\vartheta_A,\vartheta_B)]$ with Eq.~\eqref{eq:Pauli-corr-2q} and the angle-addition identities gives Eq.~\eqref{eq:p-loc-2q} in terms of $\Theta \equiv \vartheta_A + \vartheta_B$. Substituting Eq.~\eqref{eq:p-loc-2q} and its $\varphi$-derivatives into Eq.~\eqref{eq:CFI-def} yields
	\begin{equation}
		F_C^{\mathrm{loc}}(\vartheta_A,\vartheta_B)
		= \frac{c_0^2\sin^2(\Theta - \varphi)}{1 - c_0^2\cos^2(\Theta - \varphi)}.
		\label{eq:FC-loc-2q}
	\end{equation}
	Since $1 - c_0^2\cos^2(\Theta-\varphi) - \sin^2(\Theta-\varphi) = (1-c_0^2)\cos^2(\Theta-\varphi) \ge 0$, Eq.~\eqref{eq:FC-loc-2q} is tightly bounded above by $c_0^2 = 4\TS_{AB}^2$, proving Eq.~\eqref{eq:FC-loc-max}. Equality holds at $\Theta = \varphi \pm \pi/2$ (and at all regular directions $\Theta - \varphi \notin \pi\mathbb{Z}$ when $|c_0| = 1$, with singular directions $\Theta - \varphi = n\pi$ treated as in Appendix~\ref{app:single}).
	
	\subsection{Proof of the tight separable and single-copy LOCC upper bound}
	
	We now prove Eq.~\eqref{eq:FC-SEP-max}: across the closed domain $(\mu,\eta_A,D_B) \in [0,1]\times[0,1]\times[-1,1]$, every discrete-outcome separable POVM on a single copy of $\rho(t)$ obeys $F_C^{\mathrm{SEP}}(\varphi) \le c_0^2 = 4\TS_{AB}^2$. The same bound therefore holds for every multi-round adaptive LOCC measurement with a discrete final outcome set on a single probe pair without shared ancillary entanglement.
	
	Expanding Eq.~\eqref{eq:rho-final-2q} in the two-qubit Pauli basis with real resonant $G_A$ ($\eta_A = G_A^2$) and $c_0 = \mu G_A D_B$ (so $c_0^2 = \mu^2\eta_A|D_B|^2 \le \eta_A \le 1$) gives
	\begin{align}
		\rho(t) &= \frac{1}{4}\Bigl[I_4 + (1-\eta_A)(\sigma_z^{(A)}\otimes I_B) \nonumber\\
		&\quad + \mu\eta_A(\sigma_z^{(A)}\otimes\sigma_z^{(B)}) \nonumber\\
		&\quad + c_0\cos\varphi\,(\sigma_x^{(A)}\otimes\sigma_x^{(B)} - \sigma_y^{(A)}\otimes\sigma_y^{(B)}) \nonumber\\
		&\quad + c_0\sin\varphi\,(\sigma_x^{(A)}\otimes\sigma_y^{(B)} + \sigma_y^{(A)}\otimes\sigma_x^{(B)})\Bigr].
		\label{eq:rho-Pauli-2q}
	\end{align}
	
	Let $\{E_k\}$ be any discrete separable POVM on $\mathcal{H}_A \otimes \mathcal{H}_B \cong \mathbb{C}^2 \otimes \mathbb{C}^2$. Each separable effect $E_k \ge 0$ decomposes into a finite sum of nonzero positive semidefinite product operators, $E_k = \sum_{j=1}^{m_k} A_{kj}\otimes B_{kj}$ ($A_{kj} \ge 0$, $B_{kj} \ge 0$). Replacing outcome $k$ by the refined outcomes $(k,j)$ defines a valid product-effect POVM with probabilities $p(k,j|\varphi) = \Tr[\rho(t)(A_{kj}\otimes B_{kj})]$ summing to $p(k|\varphi) = \sum_j p(k,j|\varphi)$. Each $p(k,j|\varphi)$ is smooth and nonnegative on $\mathbb{R}$, so any zero $p(k,j|\varphi_0) = 0$ is a minimum with $\partial_\varphi p(k,j|\varphi_0) = 0$. For every $k$ with $p(k|\varphi_0) > 0$, Cauchy--Schwarz then yields
	\begin{equation}
		\begin{split}
			\frac{[\partial_\varphi p(k|\varphi_0)]^2}{p(k|\varphi_0)} &= \frac{\left(\sum_{j:\,p(k,j)>0} \partial_\varphi p(k,j|\varphi_0)\right)^2}{\sum_{j:\,p(k,j)>0} p(k,j|\varphi_0)} \\
			&\le \sum_{j:\,p(k,j)>0} \frac{[\partial_\varphi p(k,j|\varphi_0)]^2}{p(k,j|\varphi_0)}.
		\end{split}
		\label{eq:sep-refinement}
	\end{equation}
	Coarse-graining therefore cannot increase CFI, so it suffices to bound an arbitrary discrete product-effect POVM $\{E_k = A_k \otimes B_k\}$.
	
	Parametrize each nonzero product effect as
	\begin{equation}
		\begin{split}
			E_k &= \alpha_k \bigl(I_A + \mathbf{x}_k\cdot\boldsymbol{\sigma}^{(A)}\bigr) \\
			&\quad \otimes \bigl(I_B + \mathbf{y}_k\cdot\boldsymbol{\sigma}^{(B)}\bigr),
		\end{split}
		\label{eq:prod-POVM}
	\end{equation}
	where $\alpha_k = \tfrac{1}{4}\Tr(A_k)\Tr(B_k) > 0$ and $|\mathbf{x}_k|, |\mathbf{y}_k| \le 1$. By linear independence of the Pauli tensor products, completeness $\sum_k E_k = I_4$ enforces $\sum_k \alpha_k = 1$, $\sum_k \alpha_k \mathbf{x}_k = \mathbf{0}$, $\sum_k \alpha_k \mathbf{y}_k = \mathbf{0}$, and $\sum_k \alpha_k \mathbf{x}_k \mathbf{y}_k^{\mathsf{T}} = 0$. Writing the transverse components in polar form, $(x_{k,x}, x_{k,y}) = \rho_{k,A}(\cos\vartheta_{k,A}, \sin\vartheta_{k,A})$ and $(y_{k,x}, y_{k,y}) = \rho_{k,B}(\cos\vartheta_{k,B}, \sin\vartheta_{k,B})$, evaluating $p_k(\varphi) = \Tr[\rho(t)E_k]$ from Eq.~\eqref{eq:rho-Pauli-2q} yields
	\begin{equation}
		\begin{gathered}
			p_k(\varphi) = \alpha_k\bigl(1 + v_k + c_0\widetilde{c}_k(\varphi)\bigr), \\
			\partial_\varphi p_k(\varphi) = \alpha_k c_0 \widetilde{s}_k(\varphi),
		\end{gathered}
		\label{eq:prod-pk}
	\end{equation}
	with
	\begin{align}
		v_k &\equiv (1-\eta_A)x_{k,z} + \mu\eta_A x_{k,z} y_{k,z}, \nonumber\\
		\widetilde{c}_k(\varphi) &\equiv \rho_{k,A}\rho_{k,B}\cos(\vartheta_{k,A}+\vartheta_{k,B}-\varphi), \nonumber\\
		\widetilde{s}_k(\varphi) &\equiv \rho_{k,A}\rho_{k,B}\sin(\vartheta_{k,A}+\vartheta_{k,B}-\varphi).
		\label{eq:prod-vk-cs}
	\end{align}
	Completeness gives $\sum_k \alpha_k v_k = 0$ and $\sum_k \alpha_k \widetilde{c}_k(\varphi) = 0$. Setting $x \equiv |x_{k,z}| \in [0,1]$, $y \equiv |y_{k,z}| \in [0,1]$, and $r_k \equiv \sqrt{(1-x^2)(1-y^2)} \in [0,1]$, we have $\widetilde{c}_k^2 + \widetilde{s}_k^2 = \rho_{k,A}^2\rho_{k,B}^2 \le r_k^2$.
	
	Two boundary cases settle directly. When $c_0 = 0$, the outcome probabilities $p_k = \alpha_k(1 + v_k)$ are generally nonzero, but $\partial_\varphi p_k = 0$ for every $k$, giving $F_C = 0 = c_0^2$. When $|c_0| = 1$, $|c_0| = \mu\sqrt{\eta_A}|D_B|$ forces $\mu = \eta_A = |D_B| = 1$. The state is then a pure Bell state with $F_Q^{(AB)} = 1$, so $F_C \le F_Q^{(AB)}$ immediately yields $F_C \le 1 = c_0^2$.
	
	Assume now that $0 < c_0^2 < 1$. Because $0 \le \mu \le 1$, the exact diagonal term $v_k$ satisfies
	\begin{equation}
		|v_k| \le (1-\eta_A)x + \mu\eta_A xy \le (1-\eta_A)x + \eta_A xy \equiv V.
		\label{eq:vk-bound}
	\end{equation}
	Using $|c_0| \le \sqrt{\eta_A}$ and Cauchy--Schwarz on $(\eta_A x, \sqrt{\eta_A(1-x^2)})$ and $(y, \sqrt{1-y^2})$ gives the endpoint bound
	\begin{align}
		|v_k| + |c_0| r_k
		&\le (1-\eta_A)x + \eta_A xy \nonumber\\
		&\quad + \sqrt{\eta_A(1-x^2)(1-y^2)} \nonumber\\
		&\le (1-\eta_A)x + \sqrt{\eta_A^2 x^2 + \eta_A(1-x^2)} \nonumber\\
		&\le 1.
		\label{eq:sep-endpoint}
	\end{align}
	The final inequality uses $1 - (1-\eta_A)x \ge \eta_A \ge 0$ and the identity $[1 - (1-\eta_A)x]^2 - [\eta_A^2 x^2 + \eta_A(1-x^2)] = (1-\eta_A)(1-x)^2 \ge 0$. In particular, $1 - v_k - c_0\widetilde{c}_k \ge 1 - (|v_k| + |c_0|r_k) \ge 0$ for every $k$.
	
	We next prove the core inequality $\widetilde{s}_k^2 \le 1 - (v_k + c_0\widetilde{c}_k)^2$. Since $\widetilde{s}_k^2 \le r_k^2 - \widetilde{c}_k^2$, it suffices to show that the strictly convex quadratic
	\begin{equation}
		q(c) \equiv 1 - r_k^2 - v_k^2 + (1-c_0^2)c^2 - 2c_0 v_k c
		\label{eq:sep-q}
	\end{equation}
	is nonnegative on $[-r_k, r_k]$. At both endpoints, Eq.~\eqref{eq:sep-endpoint} gives $q(\pm r_k) = 1 - (v_k \pm c_0 r_k)^2 \ge 0$. The unconstrained minimum of $q(c)$ sits at $c_* = c_0 v_k / (1-c_0^2)$ with value $q(c_*) = 1 - r_k^2 - v_k^2/(1-c_0^2)$. Suppose for contradiction that $|c_*| < r_k$ and $q(c_*) < 0$; equivalently,
	\begin{equation}
		\begin{gathered}
			c_0^2 v_k^2 < (1-c_0^2)^2 r_k^2, \\
			v_k^2 > (1-c_0^2)(1-r_k^2).
		\end{gathered}
		\label{eq:sep-contradict}
	\end{equation}
	Multiplying the second inequality by $c_0^2 > 0$, chaining with the first, and dividing by $1-c_0^2 > 0$ gives $c_0^2(1-r_k^2) < (1-c_0^2)r_k^2$, hence $c_0^2 < r_k^2 \le 1 - x^2$. Direct expansion, however, verifies the algebraic identity
	\begin{align}
		(1-c_0^2)(1-r_k^2) - V^2
		&= \eta_A(1-\eta_A)x^2(1-y)^2 \nonumber\\
		&\quad + y^2(1 - x^2 - c_0^2) \nonumber\\
		&\quad + (\eta_A - c_0^2)x^2(1 - y^2).
		\label{eq:sep-identity}
	\end{align}
	Since $\eta_A \in [0,1]$, $1 - x^2 - c_0^2 > 0$, and $c_0^2 \le \eta_A$, every term on the right-hand side is nonnegative. Combining Eqs.~\eqref{eq:vk-bound} and \eqref{eq:sep-identity} gives $v_k^2 \le V^2 \le (1-c_0^2)(1-r_k^2)$, contradicting Eq.~\eqref{eq:sep-contradict}. Thus $q(c) \ge 0$ on $[-r_k, r_k]$, and setting $c = \widetilde{c}_k$ yields $\widetilde{s}_k^2 \le (1 + v_k + c_0\widetilde{c}_k)(1 - v_k - c_0\widetilde{c}_k)$.
	
	Finally, no zero-probability outcome can produce a singular limiting CFI contribution when $0 < c_0^2 < 1$. Indeed, $p_k(\varphi_0) = 0$ requires $|v_k| + |c_0|r_k = 1$, saturating Eq.~\eqref{eq:sep-endpoint}. If $r_k > 0$, then $x < 1$, so saturating the final inequality in Eq.~\eqref{eq:sep-endpoint} forces $\eta_A = 1$; this yields $1 = \mu x y + |c_0|\sqrt{(1-x^2)(1-y^2)} < x y + \sqrt{(1-x^2)(1-y^2)} \le 1$ (since $|c_0| < 1$ and $r_k > 0$), a contradiction. Thus $p_k(\varphi_0) = 0$ forces $r_k = 0$, hence $\rho_{k,A}\rho_{k,B} = 0$, $\widetilde{c}_k(\varphi) = \widetilde{s}_k(\varphi) \equiv 0$, and $p_k(\varphi) = \alpha_k(1+v_k) \equiv 0$ identically for all $\varphi \in \mathbb{R}$. The same conclusion applies to any unrefined separable effect $E_k = \sum_j A_{kj}\otimes B_{kj}$ with $p(k|\varphi_0) = 0$, so quadratic probability zeros cannot occur for discrete separable POVMs when $0 < c_0^2 < 1$, and pointwise and local-limiting CFIs coincide identically (while at $|c_0| = 1$, $F_C(\varphi) \le F_Q^{(AB)} = 1$ holds for every $\varphi$ and therefore also in the local limit $\varphi \to \varphi_0$). For every outcome with $p_k > 0$, dividing by $1 + v_k + c_0\widetilde{c}_k > 0$ and using $1 - v_k - c_0\widetilde{c}_k \ge 0$ to extend the sum over all $k$ gives
	\begin{align}
		F_C(\{E_k\})
		&= c_0^2 \sum_{k:\,p_k > 0} \frac{\alpha_k \widetilde{s}_k^2}{1 + v_k + c_0\widetilde{c}_k} \nonumber\\
		&\le c_0^2 \sum_{k:\,p_k > 0} \alpha_k\bigl(1 - v_k - c_0\widetilde{c}_k\bigr) \nonumber\\
		&\le c_0^2 \sum_k \alpha_k\bigl(1 - v_k - c_0\widetilde{c}_k\bigr) = c_0^2 = 4\TS_{AB}^2,
		\label{eq:sep-CFI-bound}
	\end{align}
	where the final equality uses $\sum_k \alpha_k = 1$ and $\sum_k \alpha_k v_k = \sum_k \alpha_k \widetilde{c}_k = 0$. Every multi-round adaptive LOCC measurement with a discrete final outcome set on a single copy of $\rho(t)$ without shared ancillary entanglement induces a separable POVM with a discrete outcome set, so $F_C^{\mathrm{LOCC}} \le F_C^{\mathrm{SEP}} \le c_0^2 = 4\TS_{AB}^2$. Since the product equatorial projective measurement~\eqref{eq:Pi-loc-2q} attains $c_0^2$ locally at $\vartheta_A + \vartheta_B = \varphi \pm \pi/2$, the bound~\eqref{eq:FC-SEP-max} is tight.
	
	\subsection{Hybrid phase-shifted trace-distance derivation}
	
	For two evolved states~\eqref{eq:rho-final-2q} sharing $\mu$ with phases separated by $\zeta \in (0,2\pi)$, the difference $\rho(\varphi+\zeta;t) - \rho(\varphi;t)$ is nonzero only at $(1,4)$ and $(4,1)$, with upper-right entry $w(t)(e^{-i\zeta}-1)$ of modulus $2|w(t)|\,|\sin(\zeta/2)| = 2\TS_{AB}(t)|\sin(\zeta/2)|$. Its four eigenvalues are $\pm 2\TS_{AB}(t)|\sin(\zeta/2)|$, $0$, and $0$, which immediately yields Eq.~\eqref{eq:D1-2q} away from simple sign-changing zeros of $G_A$ or $D_B$.
	
	\section{Auxiliary channel formulas and symbolic zero sets}\label{app:channels}
	
	\subsection{Piecewise single-fluctuator kernel and Lorentzian survival-amplitude ODE}
	
	Setting $\nu = \lambda_B$ and $\gamma = \xi/\lambda_B > 0$ in Eq.~\eqref{eq:K-RTN} yields the dimensionless single-fluctuator colored-noise kernel integrated in Eq.~\eqref{eq:Omega-col}:
	\begin{equation}
		\begin{aligned}
			&\kappa(\tau,\gamma) = \\
			&\begin{cases}
				e^{-\gamma\tau}\!\left[\cos(\omega_\gamma \tau) + \tfrac{\gamma}{\omega_\gamma}\sin(\omega_\gamma \tau)\right], & 0 < \gamma < 2, \\[6pt]
				e^{-2\tau}(1 + 2\tau), & \gamma = 2, \\[4pt]
				e^{-\gamma\tau}\!\left[\cosh(k\tau) + \tfrac{\gamma}{k}\sinh(k\tau)\right], & \gamma > 2,
			\end{cases}
		\end{aligned}
		\label{eq:kappa-piecewise}
	\end{equation}
	with $\omega_\gamma = \sqrt{4-\gamma^2}$ and $k = \sqrt{\gamma^2 - 4}$.
	
	For the resonant Lorentzian spectral density $J(\omega)$ in Eq.~\eqref{eq:J-Lorentz}, extending the frequency integral over the entire real line gives the exponential reservoir correlation function by residue calculus:
	\begin{equation}
		\begin{split}
			f(t-t') &= \int_{-\infty}^{\infty} J(\omega) e^{i(\omega_0-\omega)(t-t')}\,d\omega \\
			&= \frac{\gamma_{0A}\lambda_A}{2} e^{-\lambda_A|t-t'|}.
		\end{split}
		\label{eq:f-Lorentz-int}
	\end{equation}
	The excited-state survival amplitude obeys $\dot{G}_A(t) = -\int_0^t f(t-t') G_A(t')\,dt'$ with $G_A(0) = 1$. Differentiating once with respect to $t$ and using $\partial_t f(t-t') = -\lambda_A f(t-t')$ for $t > t'$ yields
	\begin{equation}
		\begin{gathered}
			\ddot{G}_A(t) + \lambda_A\dot{G}_A(t) + \frac{1}{2}\gamma_{0A}\lambda_A G_A(t) = 0, \\
			G_A(0) = 1, \quad \dot{G}_A(0) = 0,
		\end{gathered}
		\label{eq:GA-ODE}
	\end{equation}
	whose solutions in the weak- and strong-coupling regimes are Eqs.~\eqref{eq:GA-phys} and \eqref{eq:GA-osc}. These solutions also verify $|G_A(t)| \le 1$ directly, ensuring $\eta_A(t) \in [0,1]$ and the CPTP validity of Eq.~\eqref{eq:KA-Kraus}. In weak and critical coupling, $\dot{G}_A(t) = -(\gamma_{0A}\lambda_A/\chi_A)\,e^{-\lambda_A t/2}\sinh(\chi_A t/2) \le 0$ from $G_A(0) = 1$ (with $\dot{G}_A(t) = -(\gamma_{0A}\lambda_A t/2)\,e^{-\lambda_A t/2}$ at $\chi_A = 0$), so $G_A(t)$ decreases monotonically within $(0,1]$. In strong coupling, $\dot{G}_A(t) = -(\gamma_{0A}\lambda_A/\omega_A)\,e^{-\lambda_A t/2}\sin(\omega_A t/2)$ vanishes only at $t_n^{\mathrm{ext}} = 2n\pi/\omega_A$ ($n = 0, 1, 2, \ldots$), where $|G_A(t_n^{\mathrm{ext}})| = e^{-n\pi\lambda_A/\omega_A} \le 1$; since $G_A$ is monotone between consecutive stationary points, $|G_A(t)| \le 1$ for all $t \ge 0$.
	
	\subsection{Symbolic zero sets of RTN and Lorentzian survival amplitudes}
	
	In the non-CP-divisible RTN regime ($\gamma_{\mathrm{RTN}} < 2$), setting Eq.~\eqref{eq:K-RTN-osc} to zero gives $\tan(\omega_{\mathrm{RTN}} t) = -\omega_{\mathrm{RTN}}/\xi$, with positive zeros
	\begin{equation}
		t_n = \frac{n\pi - \arctan(\omega_{\mathrm{RTN}}/\xi)}{\omega_{\mathrm{RTN}}}, \qquad n = 1,2,\ldots
		\label{eq:RTN-zeros}
	\end{equation}
	Analogously, in the strong-coupling Lorentzian regime ($2\gamma_{0A} > \lambda_A$, or $2b_A > a_A$), setting Eq.~\eqref{eq:GA-osc} to zero gives $\tan(\omega_A t/2) = -\omega_A/\lambda_A$, with positive zeros
	\begin{equation}
		\begin{gathered}
			t_m^{(A)} = \frac{2}{\omega_A}\!\left[m\pi - \arctan\!\left(\frac{\omega_A}{\lambda_A}\right)\right], \\
			\tau_m^{(A)} = \frac{2}{\widetilde{q}_A}\!\left[m\pi - \arctan\!\left(\frac{\widetilde{q}_A}{a_A}\right)\right], \quad m = 1,2,\ldots
		\end{gathered}
		\label{eq:GA-zeros}
	\end{equation}
	Hence $G_A$ is strictly negative on every odd-to-even interval $(t_{2k-1}^{(A)}, t_{2k}^{(A)})$ ($k = 1,2,\ldots$).
	
	\bibliography{apssamp}
	
	\end{document}